%% file: paper_mpas_partmc.tex
\documentclass[draft]{agujournal2019}
\usepackage{url}
\usepackage{amsmath,amssymb}
\usepackage{lineno}
\usepackage{tikz}
\definecolor{orcidlogocol}{HTML}{A6CE39}
\newcommand{\orcidlogo}{\raisebox{-0.15ex}{\tikz[baseline]{\fill[orcidlogocol]
  (0,0.5ex) circle (0.75ex); \node[white,inner sep=0,font=\fontsize{3.6}{3.6}\selectfont\bfseries\sffamily]
  at (0,0.5ex) {iD};}}}
\newcommand{\orcidlink}[1]{\pdfstartlink attr{/Border[0 0 0]}
  user{/Subtype/Link/A<</Type/Action/S/URI/URI(https://orcid.org/#1)>>}%
  \orcidlogo\pdfendlink}
\usepackage{placeins}
\nolinenumbers
\let\linenumbers\relax
\draftfalse

\newcommand{\vect}[1]{\mathbf{#1}}
\newcommand{\chem}[1]{\mathrm{#1}}
\newcommand{\unit}[1]{\ensuremath{\,\mathrm{#1}}}

\makeatletter
\def\@oddhead{\vbox to 0pt{\vss\centerline{\color{ltgray}\small Preprint}\vskip24pt}}
\let\@evenhead\@oddhead
\makeatother

\begin{document}

\title{MPAS-PartMC: A Global Particle-Resolved Aerosol Model With
Flux-Matched Lagrangian Transport}

\authors{Matthew~West\affil{1}\,\orcidlink{0000-0002-7605-0050}
and Nicole~Riemer\affil{2}\,\orcidlink{0000-0002-3220-3457}}

\affiliation{1}{Department of Mechanical Science and Engineering, University
of Illinois Urbana-Champaign, Urbana, Illinois, USA}
\affiliation{2}{Department of Climate, Meteorology \& Atmospheric Sciences,
University of Illinois Urbana-Champaign, Urbana, Illinois, USA}

\correspondingauthor{Nicole Riemer}{nriemer@illinois.edu}

\input{sec_front}

\input{sec_intro}
\input{sec_model}
\input{sec_simulation}
\input{sec_aerosol}
\input{sec_mixing}
\input{sec_cost}
\input{sec_conclusions}

\input{sec_back}

\bibliography{refs_mpas_partmc}

\end{document}

%% file: sec_front.tex
\begin{keypoints}
\item The first global particle-resolved aerosol simulation follows 51 million particles through 2022 in 6 days of compute time on 512 CPU cores
\item Flux-matched Lagrangian transport keeps near-surface particle number within 1\% in a five-day test, compared with 18\% for interpolated winds
\item A single global simulation links aerosol mixing state to particle age and origin without the need for additional source tracers
\end{keypoints}

\begin{abstract}
We present MPAS-PartMC version 1.0 and the first global particle-resolved
aerosol simulation. Most global aerosol models group particles into modes or
size bins and assume that all particles in a group have the same composition.
This affects, for example, how many particles act as cloud condensation nuclei.
MPAS-PartMC instead couples PartMC-MOSAIC to MPAS-Atmosphere to track the
composition and emission history of individual computational particles. The
particles move by flux-matched Lagrangian transport, with velocities built from
the air mass fluxes of MPAS-Atmosphere. In a five-day test, this reduced the
near-surface particle number bias from 18\% with interpolated winds to 0.64\%.
Simulating 2022 at 120~km with 51 million computational particles took six days
on 512 CPU cores. Near the surface, the number of particles larger than 100~nm
was within a factor of two of measurements at 15 of 18 stations and in all ten
ocean regions. However, the simulation had too few smaller particles over the
oceans, consistent with the absence of new particle formation, and too much
sulfate, organic aerosol and black carbon aloft. Submicron aerosol near the
surface was more internally mixed over biomass-burning regions than over remote
oceans. At 0.3\% supersaturation, most cloud condensation nuclei below 1~km
were less than three days old over polluted and biomass-burning regions. Over
the tropical Pacific, they came from several continents and more than half were
older than two weeks. MPAS-PartMC can now test how assumptions about mixing
state affect global estimates of cloud condensation nuclei and aerosol
radiative effects.
\end{abstract}

\section*{Plain Language Summary}
Small particles in the air affect clouds and climate, and their effect depends
on what each particle is made of. For example, a soot particle that is coated
with sulfate behaves differently from a bare soot particle next to a separate
sulfate particle, even if the air contains the same amounts of soot and
sulfate. Most global models sort the particles into a few groups and track
only the average composition of each group. We built a global model that
instead follows a sample of about 50 million individual particles, each with
its own composition and history, through emission, chemistry, transport, cloud
processing and removal. We describe how the particles are moved with the winds
without artificial clumping and how their number is kept within bounds. We
used the model to simulate the year 2022, which is the first global simulation
of this kind. The simulated particles are broadly realistic when compared with
other models and with measurements, although there is too much sulfate, and
too much soot at high altitude. Our model shows directly how substances such
as soot and sulfate are combined in individual particles around the globe, how
old the particles are and where they came from.

%% file: sec_intro.tex
\section{Introduction}
\label{sec:intro}

The effects of an aerosol on climate depend on its \emph{mixing state}, which
is the distribution of the chemical species over the particles
\cite{Riemer2019}. Particles of the same size can differ greatly in
composition, so these effects are not determined by the size distribution and
the bulk composition alone. The mixing state influences many aerosol
properties and processes, including the activation of particles as cloud
condensation nuclei (CCN) \cite{Zaveri2010,Ching2017}, the absorption of light
by black carbon (BC) \cite{Fierce2016}, and the time scale of BC aging, in which BC
particles become hygroscopic as they collect other species \cite{Riemer2010,Fierce2015}.

Global models represent the aerosol by modes or by size sections. Within each
mode or section the particles are assumed to be internally mixed, which means that they all
have the same composition. The
mixing state is therefore set by the structure of the scheme rather than computed
\cite{Liu2012,Liu2016}. BC is a typical case. Modal schemes move BC from a
hydrophobic to a hydrophilic mode with a prescribed aging time or a
condensation rule \cite{Cooke1999,Liu2016}. However, particle-resolved simulations
show that there is no single aging time, because it varies by orders
of magnitude between day and night and between polluted and clean air
\cite{Riemer2004,Riemer2010}. Schemes with more modes or with two-dimensional
sections resolve more of the mixing state \cite{Bauer2008,Matsui2017}, but the
number of mixing classes is still chosen in advance.

Particle-resolved models avoid these assumptions. They follow a sample of
individual \emph{computational particles}, each with its own composition,
through emission, coagulation, gas-particle partitioning and removal. The
particle-resolved model PartMC \cite{Riemer2009} is coupled to the MOSAIC
chemistry and aerosol thermodynamics \cite{Zaveri2008} and has been used mostly
as a box model. WRF-PartMC extends it to the atmosphere by coupling it to the
weather model WRF, first in a single column \cite{Curtis2017} and later in three
dimensions on regional domains \cite{Curtis2024}. However, there has been no
global particle-resolved simulation until now.

Two problems must be solved to build a global particle-resolved model. The
first problem is \emph{transport}. In WRF-PartMC a computational particle
leaves a grid cell through a face with a probability given by the air mass flux
through that face, and it is placed anywhere in the neighboring cell
\cite{Curtis2024}. This stochastic transport reproduces the numerical diffusion
of a first-order upwind scheme. On a coarse global mesh it would therefore mix
neighboring populations within a few time steps and erase much of the mixing
state that a particle-resolved model is meant to resolve. In contrast,
Lagrangian particles that keep their positions do not diffuse numerically, but
it is difficult to construct their velocity field. If particles follow winds
that are interpolated from the grid of the host model, the particle number per
unit air mass drifts away from the value given by the host model's own tracer
transport, because the interpolated winds do not satisfy that model's discrete
continuity equation. Models of groundwater and ocean flow avoid this drift by
building the particle velocity from the mass fluxes through the cell faces
\cite{Pollock1988,BlankeRaynaud1997,Doos2017}. The second problem is
\emph{population control}, by which we mean keeping the number of computational
particles in every grid cell within bounds. This is difficult because particles
are emitted and removed at very different rates around the globe, and because
they move between grid cells.

\begin{figure}
\noindent\includegraphics{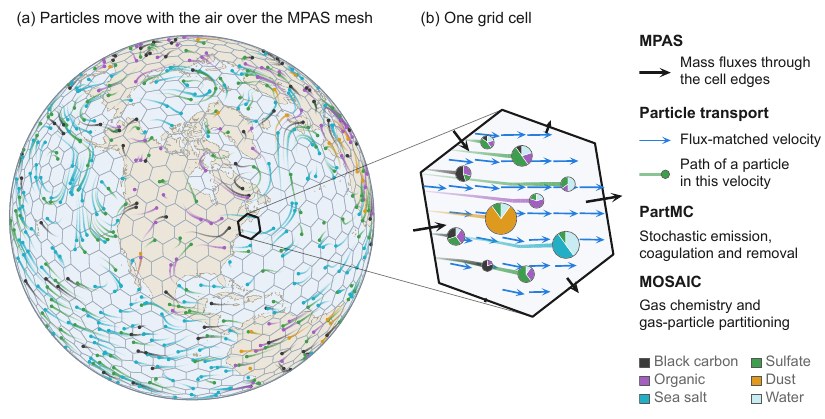}
\caption{Schematic of MPAS-PartMC.}
\label{fig:overview}
\end{figure}

This paper describes MPAS-PartMC version~1.0, which couples PartMC-MOSAIC to
the global nonhydrostatic model MPAS-Atmosphere \cite{Skamarock2012} and
solves both of these problems (Figure~\ref{fig:overview}). For transport, we also build the
particle velocity from mass fluxes, here for the mesh of MPAS, and we call the result \emph{flux-matched Lagrangian transport}. Each computational particle is a point that moves with a velocity field built from
the air mass fluxes that MPAS uses for its own tracers. The field reproduces
each of these fluxes exactly, so a uniform particle number per unit air mass
stays uniform in a steady flow. Because the particles keep their positions within the grid
cells, the transport also has no numerical diffusion.
For population control, each computational particle carries a weight, which is the number of
real particles that it represents. All weights are a constant times a power of two, and the
number of particles in a grid cell is doubled or halved
when it leaves its bounds. Boundary-layer mixing and convection act on the particles and on
the gases through the same matrices, which describe how the air in a column moves between
its layers. The
emissions, the removal processes and the oxidants are chosen so that the
simulated aerosol can be compared with reanalyses and with global aerosol
models.

We use MPAS-PartMC to carry out the first global particle-resolved aerosol
simulation. It covers the year 2022 at 120~km with a target of 20 computational particles
per grid cell, after a spin-up of three months from a clean atmosphere. Our goal is to
show that global particle-resolved modeling is feasible and to explore the scientific
questions that it can address. The paper has three specific aims. The first is to describe
the model and the configuration of the simulation, with the reason for each choice
(Sections~\ref{sec:model} and~\ref{sec:simulation}). The second is to evaluate the
simulated aerosol against observations and established global models, and to identify what
should be improved next (Section~\ref{sec:aerosol}). The third is to show what a
particle-resolved model can tell us about the global aerosol, such as how the particles are
mixed, where the CCN and the BC come from, and how the particles change with age
(Section~\ref{sec:mixing}). Section~\ref{sec:cost} discusses how the number of
computational particles affects the results, and the cost of the model.

%% file: sec_model.tex
\section{Model Description}
\label{sec:model}

\subsection{MPAS-Atmosphere and the Coupling}
\label{sec:coupling}

MPAS-Atmosphere is a nonhydrostatic model on a centroidal Voronoi mesh with
C-grid staggering and a height-based terrain-following vertical coordinate
\cite{Skamarock2012}. We use version~8.4.2. The prognostic air mass fluxes are
defined on the edges of the mesh cells, and MPAS transports its scalars
with fluxes that are averaged over the dynamics sub-steps of each time step.
We refer to a mesh cell with all its layers as a \emph{column} and to one
layer of a column as a \emph{grid cell}.

Each grid cell holds a PartMC aerosol population, which is a list of
computational particles. A computational particle stores the mass of each of
the 20 aerosol species of MOSAIC, a weight, a position, and a record of its
source, the column where it was emitted and its time of emission. The weight is the number of real particles that the computational particle
represents. The 77 gas species of the gas-phase mechanism CBM-Z \cite{Zaveri1999} are scalars of MPAS,
which transports them with the resolved winds by its standard monotonic
scheme.
Figure~\ref{fig:overview} shows the parts of MPAS-PartMC
schematically. MPAS supplies the mass fluxes through the edges of the
cells. The particles move in a velocity field that is reconstructed from
these fluxes (Section~\ref{sec:transport}). Within each grid cell, PartMC
treats the emission, coagulation and removal of the particles, and MOSAIC
treats the gas chemistry and the exchange of mass between the gases and each
particle.

After each time step of MPAS, the aerosol and the gases are advanced by a
sequence of operators, each applied once for the full step. The order is
particle transport, boundary-layer mixing, convection with removal in the
updraft, wet removal by grid-scale precipitation, dry deposition and emission
of particles, dry deposition and emission of gases, chemistry, and
coagulation. The chemistry operator relaxes the oxidants
(Section~\ref{sec:simulation}), calls MOSAIC, and then computes the
production of sulfate in cloud water.

\subsection{Flux-Matched Lagrangian Transport}
\label{sec:transport}

The position of a computational particle is a unit vector on the sphere and a
value of the vertical coordinate. The particle moves with the resolved flow.
With this flow, the particle number per unit air mass should follow the air, so
that a uniform mixing ratio of particles stays uniform. The tracer transport of MPAS has this property by construction,
because it uses the same mass fluxes as the continuity equation. In contrast, winds
that are interpolated to the particle position from reconstructed cell-center winds do
not have this property, and particles that move with them accumulate near the ground
(Section~\ref{sec:transporttests}).

\begin{figure}
\noindent\includegraphics{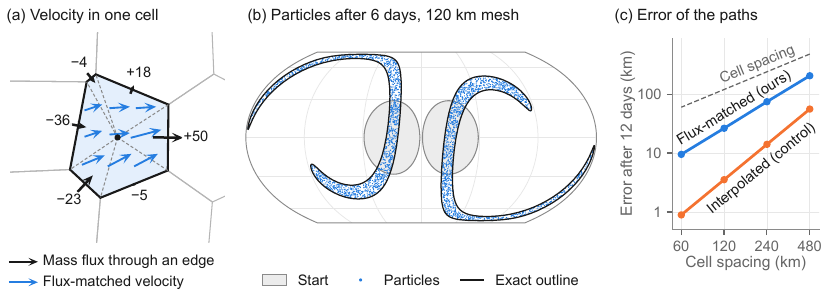}
\caption{The flux-matched velocity and the accuracy of the particle paths. (a)~The mass
fluxes through the edges of a cell (numbers, positive outward) determine the velocity
inside it. (b)~In a reversing deformational flow on the sphere, particles that start in two
disks (gray) fill the exact shape of the disks after six days. (c)~On every mesh the
root-mean-square error of the paths in this flow after 12~days is smaller than the cell
spacing.}
\label{fig:velocity}
\end{figure}

We therefore build the velocity in each cell from the cell's own
step-averaged mass fluxes, which are the fluxes that MPAS uses for its scalar
transport. Each hexagonal or pentagonal cell is divided into triangles formed
by the cell center and two adjacent vertices (Figure~\ref{fig:velocity}a). On
each triangle the horizontal mass flux is a lowest-order Raviart--Thomas field
\cite{RaviartThomas1977}. This is the vector field $\vect{a} + b\,\vect{r}$,
with a constant vector $\vect{a}$ and a constant scalar $b$, where $\vect{r}$
is the position. Its component normal to each side of the triangle is
constant along that side, and it is continuous between neighboring triangles.
The field is therefore fixed by the fluxes through the three sides of the
triangle. The fluxes through the outer sides are the edge fluxes of MPAS. For
the interior sides we require that the horizontal divergence is uniform over
the cell. This determines their fluxes up to one constant that is added to all
of them, which is a circulation around the cell center. The edge fluxes contain no information about
this circulation, so we remove it by the condition
\begin{equation}
\sum_{i=1}^n \frac{g_i}{\ell_i} = 0,
\label{eq:closure}
\end{equation}
where $n$ is the number of vertices of the cell, $\ell_i$ is the length of the
side from the cell center to vertex $i$, and $g_i$ is the mass flux through
this side, counted in the same direction around the cell center for all sides.
The vertical mass flux varies linearly in the vertical coordinate between the
fluxes of MPAS through the lower and upper faces of the grid cell. The particle
velocity is the mass flux divided by the mean of the dry-air densities of the
grid cell at the start and the end of the step.

The resulting velocity field has the same flux through every face of every grid
cell as the tracer transport of MPAS, and its mass-flux divergence is uniform
within each grid cell. We call it a \emph{flux-matched} velocity. In a steady
flow, a particle density proportional to the air density is an exact stationary
state of the particle motion, because the particle flux is then proportional to
the mass flux. In the changing winds of the simulation this state is no longer exact, but the
particles still stay very close to uniform, as we show in Section~\ref{sec:transporttests}.

This construction combines methods that are known from other fields. Models of
groundwater and oil reservoirs trace streamlines through a velocity field that
is built from the face fluxes of a finite-volume solution. \citeA{Pollock1988}
let each velocity component vary linearly between the fluxes through opposite
faces of a rectangular block, which is the lowest-order Raviart--Thomas field
on a rectangle \cite{BrezziFortin1991,JuanesMatringe2009}. The trajectory codes
Ariane and TRACMASS apply the same idea to the mass fluxes of ocean and
atmosphere models on rectangular C-grids \cite{BlankeRaynaud1997,Doos2017}.
For other cell shapes, the cell is divided into triangles or quadrilaterals,
and the interior fluxes need an additional condition
\cite{CordesKinzelbach1992,Prevost2002,Matringe2006}. \citeA{Zhang2012} do this
for polygons and compressible flow. As in our scheme, they give all parts of a
cell the same divergence and remove the circulation around the cell center.
Inside each triangle we use a simpler field than theirs, which is the one that
\citeA{ThuburnCotter2015} use to solve the shallow water equations on hexagonal
meshes of the sphere \cite<see also>{BuffaChristiansen2007,Christiansen2008}.
The conditions that \citeA{Zhang2012} and \citeA{ThuburnCotter2015} use to
remove the circulation differ in form from Equation~\eqref{eq:closure}, but
they are equivalent to it in a regular polygon.

The trajectories are integrated with one midpoint step per model time step.
The gravitational settling velocity of each particle is added to its vertical
velocity. Settling uses the Stokes velocity with the Cunningham slip
correction for the wet diameter and density of the particle, and it is
neglected for wet diameters below 0.3~$\mu$m, where it is less than 1~m per
day in the lower atmosphere. A particle cannot leave through
the surface by transport or settling.

\subsection{Tests of the Transport}
\label{sec:transporttests}

The particle velocity has to meet two requirements. Particles that are uniformly mixed in
the air must stay uniformly mixed, and their paths must be accurate on the scale of a grid
cell. We test both on the 120~km mesh of the simulation,
with its time step of 720~s, and we compare the flux-matched velocity with interpolated
winds as a control. For the interpolated winds, a wind vector is reconstructed at each cell center from
the edge velocities and interpolated linearly to the particle.

\begin{figure}
\noindent\includegraphics{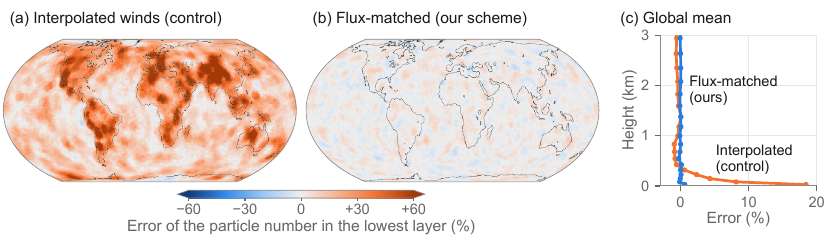}
\caption{Error of the particle number after five days in the global model, for a population
that starts uniform. In the lowest layer, interpolated winds accumulate particles over most
of the globe, especially over mountains~(a), whereas the flux-matched velocity keeps the
population uniform~(b). Each point of the maps is an average over a radius of about
500~km. (c)~Error of each model layer against its mean height above the ground.}
\label{fig:uniformity}
\end{figure}

To test the uniformity, we start the global model with a uniform number of particles per
unit air mass and 20 computational particles per grid cell. For five days the particles only
move with the resolved winds, without emissions, chemistry or removal, so they should stay
uniform. The error is the relative difference between the particle number and an Eulerian
tracer of MPAS that also starts uniform. With interpolated winds, the particles accumulate
near the ground (Figure~\ref{fig:uniformity}a,c). In the lowest layer the particle number is
4.9\% too high after one day and 18\% too high after five days. The excess is largest over
high ground, with 40\% where the ground is above 1,000~m, compared with 12\% near sea level.
We suspect that the interpolated winds are not consistent with the mass fluxes of MPAS next
to the lower boundary, and that this matters most where the terrain is steep.

With the flux-matched velocity the particles do not accumulate anywhere (Figure~\ref{fig:uniformity}b). The variations that remain in the map are the
sampling noise of 20~particles per grid cell. The error of the lowest layer is only 0.07\%
after one day and 0.64\% after five days. This small excess comes from the time integration
of the paths, because it decreases with shorter time steps. It does not build up in the
simulation of 2022, where boundary-layer mixing (Section~\ref{sec:column}) exchanges the
particles of the lowest layers within hours. In a test with this mixing and convection
switched on, the error stayed between $-0.3\%$ and $+0.5\%$ without a trend.

To test the paths, we use the reversing deformational flow of
\citeA[case~4]{NairLauritzen2010} on the sphere, which we compute outside the global model
with the same velocity construction and time step. The flow carries the particles once around
the Earth in 12~days. During the first six days it also stretches the air into long
filaments, and during the last six days it reverses this deformation, so every particle
should return to its starting point. Particles that start in two disks fill the exact
filaments after six days, with no visible spreading across their edges
(Figure~\ref{fig:velocity}b). After 12~days the root-mean-square distance of the particles
from their starting points is 26~km, which is about one fifth of the cell spacing. This error
decreases with resolution slightly faster than the cell spacing
(Figure~\ref{fig:velocity}c).

In this test the interpolated winds are better, with an error of only 4~km. The reason is that
the flux-matched velocity is only first-order accurate, because it uses no information from the neighboring
cells. We accept this lower accuracy, because position errors smaller than a grid cell have
little effect on the concentrations, whereas particles that accumulate near the ground
change them directly.

\subsection{Particle Weights and Population Control}
\label{sec:control}

If all computational particles had the same weight, their number in a grid cell
would follow the number concentration and the cell volume. For example, cells
in the upper troposphere would contain no particles and cells near sources
would contain thousands. Each computational particle therefore carries its own
weight $w = W_0\,2^{g}$, which is the number of real particles that it
represents, with an integer level $g$ and a fixed global constant $W_0$. We set
$W_0$ to the number of real particles in the initial atmosphere divided by the
target number of computational particles, which is 20 in every grid cell. This gives
$W_0 = 1.1 \times 10^{18}$.

The weight is set when the particle is created. It changes only when the
population control halves or doubles the number of particles in a grid cell,
and in coagulation. It travels with the particle, so transport never copies or
removes particles. PartMC normally makes the weight a function of particle
size \cite{DeVille2011,DeVille2019}. In a transported population, however, such a weight
would have to be restored by resampling after every condensation step and
every move between cells, and each resampling adds noise. We therefore do not tie the weight to
the size. Instead, we store $g$ as the weight class of the particle, which is the label that
tells PartMC its weight, and the weight stays the same when the particle grows. With weights that are powers of two, a particle
can be split into two particles of exactly the next lower level. The population
control uses this to double the number of particles in a grid cell, as described below.

We use 64 levels, from $g = -44$ to $g = 19$, which span 19 orders of
magnitude. The highest level that occurs in the simulation is 14, according to the snapshots
of all computational particles that we saved every ten days. At the lowest level a particle is not split further, and smaller emission
weights are raised to this level. This is rare (about one in $10^8$
particles) and has no practical effect.

After every operator that changes the number of computational particles in a
grid cell, the number is brought back between $N/2$ and $2N$ for a target
$N$. The target is 20 in the simulation of this paper.

\paragraph{Emission weights.} For a source in a grid cell, the reference
weight $w_\mathrm{n}$ is the level nearest to $1/N$ times the number of real
particles in the cell, or in the emission of the time step if that is larger. A share
$f = 0.5$ of the emitted computational particles is drawn from the mass
distribution of the source and the rest from its number distribution. Every
emitted particle receives the weight
\begin{equation}
w = \frac{w_\mathrm{n}}{(1-f) + f\,m/\bar{m}},
\label{eq:bridge}
\end{equation}
where $m$ is the dry mass of the particle and $\bar{m}$ is the mean particle
mass of the number distribution of the source. The weight is rounded at
random to one of the two neighboring levels, with probabilities that
keep its expectation. The number of emitted computational particles is also
rounded at random. The expected number and mass emitted are therefore exact.
Equation~\eqref{eq:bridge} is the balance heuristic of importance sampling
\cite{veach1995optimally}, which gives a particle the same weight whichever of
the two distributions it was drawn from. PartMC combines its number and mass
weighting in the same way \cite{DeVille2019}. Compared with number-based weighting, small particles receive about twice the weight and large particles receive much smaller weights. The computational particles in a grid cell then represent both the many small particles, which make up most of the number, and the few large particles, which contain most of the mass.

\paragraph{Halving.} A grid cell with more than $2N$ computational particles
is thinned. Each particle receives the score
\begin{equation}
r = w\left(\frac{1-f}{N_\mathrm{tot}} + \frac{f\,m}{M_\mathrm{tot}}\right),
\label{eq:score}
\end{equation}
where $N_\mathrm{tot}$ and $M_\mathrm{tot}$ are the number of real
particles and the dry mass in the cell, and $f = 0.5$ as for the emission. The score is
therefore the average of the share of the cell's number and the share of the cell's mass
that the particle represents.
Particles with a low score are over-represented, and only the half of the
particles with the lowest scores are candidates. Within each weight level the
candidates are sorted by dry mass and paired with their neighbors. One
particle of each pair is chosen with probability one half and is kept with
twice the weight, and the other is removed. This is repeated until at most
$2N$ particles remain. Each candidate is kept with probability one half, so
the number and the mass of every species are conserved in expectation. Pairing
particles of similar mass reduces the random change of the mass.

Halving also maintains the distribution of the weights. If all particles of a
grid cell have the same score, their weights have the form of
Equation~\eqref{eq:bridge}, with the same $f$ and with $\bar{m}$ equal to the mean
particle mass of the cell. Condensation, coagulation and mixing, however,
move the weights away from this form. Halving counteracts this, because it doubles the weights of particles with the lowest scores, which brings the scores closer together and the
weights back toward Equation~\eqref{eq:bridge}.

\paragraph{Doubling.} A grid cell with fewer than $N/2$ computational
particles is refilled. Every particle of the highest weight level in the cell
becomes two particles of half the weight. One of the two stays in place, and the other is placed at a random horizontal
position and height within the grid cell. Doubling conserves the number and
the mass of every species exactly.

Doubling cannot refill a grid cell that has lost all of its particles. Such a cell stays
empty until a new particle is moved or emitted into it, and this particle is then doubled.
This is too rare to affect the results. In the snapshots only about one grid cell in a
million is empty, and nearly all of these are at low altitude over the Southern Ocean.

\paragraph{Performance in the simulation.} The population control kept the number of computational
particles stable throughout 2022. The total stayed at 51~million, and the median number per
grid cell was between 17 and 24 from the surface to the top of the model. The weights made
this possible. The number of real particles differs greatly between grid cells and between
small and large particles, and with equal weights the number of computational particles would
differ just as much. In our scheme the particles have different weights instead, and the largest
weights are at least 250,000 times the smallest ones in every snapshot, even without the 0.1\% of the particles at each
end of the range.

The population control also changed the mass of the aerosol very little. We summed the sulfate that halving and
coagulation added or removed over the 457 days of the simulation, including the spin-up. The
sums are just $-0.3$\% and $+0.6$\% of the mean global sulfate burden, even though the sulfate in the
atmosphere was replaced more than fifty times during this period. The implications of the
limited number of computational particles for the simulated aerosol are discussed in
Section~\ref{sec:sampling}.

\subsection{Boundary-Layer Mixing and Convection}
\label{sec:column}

So far we have described how the resolved winds transport the gases and the particles. On a
120~km mesh, however, much of the vertical transport is by turbulence in the boundary layer
and by convective updrafts and downdrafts, which are too small to be resolved. The physics schemes of MPAS compute the
effect of these motions on heat, momentum and water, but not on other tracers.
We therefore compute it here, with the same operator for the gases and for the
particles.

For boundary-layer mixing, the implicit diffusion step with the eddy
diffusivity for heat of the YSU scheme \cite{Hong2006} is
$\vect{A}\,\vect{q}^{\mathrm{new}} = \vect{q}^{\mathrm{old}}$ for the mixing
ratios $\vect{q}$ of the layers of a column. A particle has a mass and not a
mixing ratio, so we write the step for the layer contents $\vect{m} =
\vect{D}\,\vect{q}$, where $\vect{D}$ is the diagonal matrix of the layer air
masses. It becomes $\vect{m}^{\mathrm{new}} =
\vect{T}\,\vect{m}^{\mathrm{old}}$ with $\vect{T} =
\vect{D}\vect{A}^{-1}\vect{D}^{-1}$. The matrix $\vect{T}$ is a
\emph{transition matrix} of the column. Its entries are non-negative and its
columns sum to one, so $T_{ij}$ is the fraction of the content of layer $j$
that moves to layer $i$. The gases are multiplied by $\vect{T}$. A particle in
layer $j$ moves to layer $i$ with probability $T_{ij}$ and to a random height
within that layer, and it keeps its horizontal position. With this method,
particles that are well mixed in the column stay well mixed on average, whatever the time
step. With a random walk of the particles in continuous height, in contrast, this would be
true only for time steps much shorter than 720~s.

Convective transport uses a transition matrix built from the updraft and
downdraft mass fluxes and the detrainment rates of the
new Tiedtke scheme \cite{ZhangWang2017}.
Each layer gives air to the updraft and to the downdraft at their entrainment
rates. That air leaves the plume in the layers above or below in proportion to the
detrainment there, and the air around the plumes subsides to compensate.
Entrainment is the detrainment plus the change of the mass flux across the
layer, as in the Tiedtke scheme. The same
amount of air therefore enters and leaves each layer, so a tracer that is well mixed
in the column stays well mixed. When more than half of the air of
a layer would leave in one time step, the matrix is built for a shorter step
and raised to a power. The paths from the layer where air enters the updraft
to the layer where it leaves are also used for wet removal in the updraft
(Section~\ref{sec:removal}).

\subsection{Emission of Particles}
\label{sec:emissions}

MPAS-PartMC emits particles from six groups of anthropogenic sectors, fires,
sea salt and mineral dust. This section describes how these emissions become
computational particles, while the emission fluxes themselves are described in
Section~\ref{sec:simulation}. Emission inventories only report the emitted mass, so we have to choose the size
and the mixing state of the emitted particles. We keep the sources apart, as
WRF-PartMC does \cite{Curtis2024}, because if all the sources in a grid cell emitted the
same mixture, the simulated mixing state would be close to internal from the start. Each source emits its own particles, with its own size
distribution and composition. Particles from different sources become mixed
only later, when they coagulate or when the same gases condense on them.

The anthropogenic sectors and fires emit carbonaceous particles. Following the
recommendations of AeroCom, a project that compares global aerosol models
\cite{Dentener2006}, these are lognormally distributed
with a geometric standard deviation of 1.8. The number geometric mean
diameter is 30~nm for transport, energy and industry, fuel exploitation and
shipping, and 80~nm for buildings, agricultural and waste burning, and fires.
The particles consist of BC and primary organic matter, in the ratio of the
emission fluxes of their sector or fires in that column at that time. Organic
matter is 1.4 times the organic carbon of the inventory \cite{WhiteRoberts1977}.

Sea salt particles consist of sodium and chloride and have dry diameters
between 0.07 and 10~$\mu$m, with the size distribution of \citeA{Gong2003}.
Dust particles have diameters between 0.1 and 20~$\mu$m, which follow the
brittle-fragmentation distribution of \citeA{Kok2011}. Most of the dust mass
is in a few large particles. Each emission of dust in a column therefore draws
two computational particles from the mass distribution and one from the number
distribution, and the weights follow Equation~\eqref{eq:bridge} with the
shares of the draws. Sea salt and dust enter the lowest layer. MPAS-PartMC has no
new particle formation.

Every emitted particle carries a record of its source, the column where it was
emitted and the time of emission. The sources are the six anthropogenic groups, fires, sea
salt, dust and the initial background. For the results in this paper, the
columns are grouped into nine continental source regions, the Arctic, and the
remaining land and ocean (Section~\ref{sec:bc}). Transport and chemistry do
not change this record. A particle formed by coagulation keeps the records of its
parents, up to 20, but our output contains only one of them, and we
estimate the effect of this in Section~\ref{sec:mixing}. We can therefore divide any result
by the origin of the particles, and we know their age without an additional tracer.

\subsection{Dry Deposition and Wet Removal}
\label{sec:removal}

Particles in the lowest layer are removed by dry deposition with a velocity
that depends on their size, from the scheme of \citeA{Zhang2001} as
implemented in PartMC. A particle is removed with the probability
$1-\exp(-v_\mathrm{d}\Delta t/\Delta z)$, where $v_\mathrm{d}$ is its
deposition velocity, $\Delta t$ the time step and $\Delta z$ the depth of the
layer. Gases are deposited with prescribed velocities
(Section~\ref{sec:simulation}).

Particles and gases are also removed by clouds and precipitation, which we take
from the physics schemes of MPAS. In-cloud removal by
grid-scale precipitation uses the rate at which the WSM6 microphysics
\cite{HongLim2006} converts cloud condensate to precipitation, as in the global aerosol
model ECHAM5-HAM \cite{croft2010incloud}. In one time step a layer loses the
fraction
\begin{equation}
p = \frac{P\,\Delta t}{q_\mathrm{c} + q_\mathrm{i} + P\,\Delta t}\;
\min\!\left(1, \frac{R_\mathrm{sfc}}{R_\mathrm{col}}\right)
\label{eq:wet}
\end{equation}
of its activated particles, where $P$ is the production rate of precipitation
in the layer, $q_\mathrm{c}$ and $q_\mathrm{i}$ are the mixing ratios of cloud
water and cloud ice, $R_\mathrm{col}$ is the production summed over the column
and $R_\mathrm{sfc}$ is the precipitation that reaches the surface. WSM6
divides the time step into sub-steps of 120~s, and we use the value of $P$
from the final sub-step for the whole time step. The first factor is the
fraction of the cloud water and ice that turns into precipitation during the time step, and
it corresponds to the loss rate in ECHAM5-HAM. The second factor is our simplified treatment
of the evaporation of precipitation, which returns particles to the air. The
fraction is multiplied by the cloud fraction of the grid cell, which is not
allowed to fall below 0.1. A particle is activated if its critical supersaturation, above
which it grows into a cloud drop, is below a threshold, and each activated particle is removed
with probability $p$. Section~\ref{sec:chem} describes how we compute the critical
supersaturation, and the thresholds are listed in Section~\ref{sec:wetparams}. Soluble gases are removed with the same fraction times a
prescribed dissolved share for each gas.

In a convective updraft, the fraction of the activated particles that is
removed equals the fraction of the condensed water that falls as
precipitation. ECHAM5-HAM applies the same principle layer by layer
\cite{croft2012convective}, whereas we use one fraction for the whole updraft. We
take the convective precipitation at the surface from the new Tiedtke scheme, and
we compute the condensed water from the paths of the air through the updraft
(Section~\ref{sec:column}). Air that enters at layer $j$ and leaves at layer
$k$ has condensed the difference between its water vapor mixing ratio at entry
and the saturation mixing ratio at exit. The precipitation is divided by the
water condensed on all paths of the column, and the resulting fraction applies
to every path with condensation.

Below 258~K, in-cloud removal by grid-scale precipitation is multiplied by the
liquid fraction of the condensate, because precipitation that forms from ice removes little of the
aerosol \cite{cozic2007scavenging}. This does not apply to particles that consist mainly of
dust or of BC, because they act as ice nuclei. At 258~K and above, all
condensate removes aerosol as liquid, since in mixed-phase cloud the aerosol
in the droplets is collected by riming. The global chemistry model GEOS-Chem uses the same
rule
\cite{wang2011arcticbc}. Below-cloud scavenging by rain and snow uses the
size-dependent coefficients of \citeA{wang2014belowcloud} with the wet
diameter of each particle. Nitric acid is washed out below cloud by
grid-scale rain at the rate $K R$, with $K = 1\unit{cm^{-1}}$ and $R$ the
local precipitation flux \cite{liu2001pb210}.

\subsection{Gas Chemistry and Aerosol Thermodynamics}
\label{sec:chem}

Version~2 of MOSAIC \cite{Zaveri2008} is called through the interface of PartMC
for every grid cell and time step, with the temperature and pressure of the grid cell
and the particles that are in the grid cell at that moment. MOSAIC integrates
the gas-phase mechanism CBM-Z \cite{Zaveri1999}, computes the equilibrium
phase state and water content of each particle, and integrates the mass
transfer of sulfuric acid, nitric acid, hydrochloric acid, ammonia,
methanesulfonic acid and the condensable organic gases between the gas and
every particle. The partitioning of nitric acid and ammonia to coarse sea
salt and dust is part of this calculation and is not parameterized
separately. Secondary organic aerosol forms by condensation of
eight lumped products of the oxidation of aromatic compounds, alkanes, alkenes and
monoterpenes. The relative humidity passed to MOSAIC is limited to 99\%. The
heterogeneous hydrolysis of $\chem{N_2O_5}$ on particles is not active, so
the formation of nitrate at night is underestimated where this reaction
would be a major source.

The critical supersaturation of each particle is computed from its dry
composition with $\kappa$-K\"ohler theory \cite{Petters2007}. The
hygroscopicity $\kappa$ is 1.28 for sea salt, 0.65 for sulfate, nitrate and
ammonium, 0.1 for organic matter and dust, and 0 for BC. The value for primary
organic matter is taken from the global model CAM5 \cite{Liu2012}.

\subsection{Sulfate Production in Cloud Water}
\label{sec:aqueous}

MOSAIC has no aqueous chemistry, but in global models more than half of the
sulfate is made in cloud water \cite{Textor2006,Liu2012}. We therefore add a
bulk scheme of the kind used in GEOS-Chem \cite{Park2004}. In every grid cell
with liquid cloud water above 258~K, $\chem{SO_2}$ is oxidized by
$\chem{H_2O_2}$ and by $\chem{O_3}$ in the cloudy fraction of the cell, with
the in-cloud liquid water content, Henry's law, the dissociation equilibria and
the rate constants of \citeA{Seinfeld2006}.

The rate of the $\chem{O_3}$ path depends strongly on the pH, which is
computed in every cloudy grid cell from the charge balance of the cloud water,
as in GEOS-Chem \cite{Alexander2012,Shah2020}. The ions are those of the
activated particles and of the dissolved $\chem{HNO_3}$, $\chem{NH_3}$,
$\chem{SO_2}$ and $\chem{CO_2}$. The pH is computed four times per time step, so
that it responds to the sulfate that is produced.

The sulfate is added to the particles that activate at a supersaturation of
0.2\%, which is typical of marine stratocumulus \cite{Mann2010}. Each real
particle receives the same amount. This corresponds to one cloud drop per
activated particle with equal sulfate production in each drop. The added
sulfate changes the mixing state, because it goes only to the particles that
are already hygroscopic enough to activate. Convective clouds are not included
in the aqueous chemistry, as in CAM5 \cite{Liu2012}.

\subsection{Coagulation}
\label{sec:coagulation}

Coagulation is computed by PartMC in every grid cell and time step with the
Brownian kernel and the stochastic algorithm for weighted particles of
\citeA{DeVille2011}. A coagulation event between two
computational particles of different weights conserves mass only in
expectation.

%% file: sec_simulation.tex
\section{The Simulation of 2022}
\label{sec:simulation}

The simulation runs from 1~October 2021, 00~UTC, to 1~January 2023 with one
configuration and one version of the code. October to December 2021 are
spin-up, and all results are for the year 2022. The mesh is the
quasi-uniform 120~km mesh of MPAS with 40,962 columns and 55 layers up to
30~km, which gives 2.25~million grid cells. The time step is 720~s. The
physics is the mesoscale reference suite of MPAS, which includes the WSM6
microphysics \cite{HongLim2006}, the new Tiedtke convection scheme
\cite{ZhangWang2017}, the YSU boundary-layer scheme \cite{Hong2006}, the Noah
land surface model \cite{ChenDudhia2001} and the RRTMG radiation schemes
\cite{Iacono2008}. The aerosol does not act on radiation or clouds, so the meteorology does not depend on the aerosol. The target of the
population control is 20 computational particles per grid cell at all levels,
which gives about 50~million computational particles.

The simulation is meant to be compared with observations and with other
models for the same period. We chose the configuration in
Table~\ref{tab:config} for this purpose, as explained in the rest of this
section.

\begin{table}
\caption{Configuration of the simulation.}
\label{tab:config}
\centering
\small
\begin{tabular}{p{0.21\textwidth}p{0.42\textwidth}p{0.29\textwidth}}
\hline
Item & Choice & Source \\
\hline
Period & \multicolumn{2}{@{\hspace{\tabcolsep}}l}{October 2021 to December 2022, the first three months as spin-up} \\
Mesh & \multicolumn{2}{@{\hspace{\tabcolsep}}l}{Quasi-uniform, 120~km, 40,962 columns, 55 layers up to 30~km} \\
Time step & 720~s & \\
Particles & \multicolumn{2}{@{\hspace{\tabcolsep}}l}{About 20 computational particles per grid cell, 50~million in total} \\
Physics & Mesoscale reference suite of MPAS & \\
Meteorology & Horizontal wind nudged to GFS analyses at all levels, time
scale 6~h & \citeA{zhang2014nudging} \\
Sea surface & Daily sea surface temperature and sea ice from the analyses & \\
Initial aerosol & Uniform background, $10^7$ particles per kg of air & \\
Anthropogenic emissions & EDGAR v8.1 for 2022, monthly, by sector &
\citeA{EDGAR81} \\
Emission heights & Profiles by sector for elevated sources &
\citeA{bieser2011vertical} \\
Fires & QFED v2.6r1, daily, profiles by latitude band &
\citeA{Darmenov2015}, \citeA{Dentener2006} \\
Volcanic $\chem{SO_2}$ & Satellite catalogue of degassing and daily eruption
database & \citeA{fioletov2023catalogue}, \citeA{carn2017volcanic} \\
Dimethyl sulfide & Seawater climatology, emitted as dimethyl sulfide &
\citeA{Hulswar2022}, \citeA{Nightingale2000} \\
Sea salt & Online, wind dependent & \citeA{Gong2003} \\
Dust & Online, scaled to the emission of MERRA-2 & \citeA{TegenFung1994},
\citeA{Kok2011} \\
Biogenic gases & Online isoprene and monoterpenes & \citeA{Guenther1993} \\
Soil and lightning NO & Monthly soil emission; flash rate from convective
cloud top & \citeA{hudman2012soilnox}, \citeA{price1992lightning} \\
Oxidants & $\chem{O_3}$ and $\chem{H_2O_2}$ relaxed to the CAMS reanalysis,
time scale 2~days & \citeA{Inness2019} \\
Activation for removal & Critical supersaturation below 0.2\% in grid-scale
cloud, 0.5\% in updrafts & \\
$\chem{SO_2}$ dry deposition & Velocity by surface type &
\citeA{rotstayn2002sulfur} \\
\hline
\end{tabular}
\end{table}

\subsection{Meteorology}

A free-running model loses the observed weather within about a week. After that, its
differences from measurements are caused by errors in the weather as well as in the aerosol. We therefore nudge the horizontal wind, which means that
we relax it toward the operational analyses of the Global Forecast System (GFS)
\cite{ncep_gfs_analysis} with the tendency $\rho\,(u_\mathrm{a} - u)/\tau$,
where $u$ is the wind normal to a cell edge, $u_\mathrm{a}$ is the analyzed
wind interpolated linearly in time between the six-hourly analyses, and $\tau =
6$~h at all levels. Only the wind is nudged, as recommended by
\citeA{zhang2014nudging}, who compared nudging strategies for aerosol studies
in CAM5. Nudging only the wind reproduces the observed transport, whereas
nudging the temperature as well changes the clouds and the precipitation, and
with them the wet removal. The simulation of the global
model CAM-chem that we compare with in Section~\ref{sec:aerosol} is nudged to a reanalysis in a similar way
\cite{Emmons2020}, and analysis nudging has been used with MPAS before
\cite{bullock2018mpasfdda}. The analyses are interpolated to the edges and
levels of the mesh by the initialization program of MPAS. The sea surface
temperature and the sea ice are updated daily from the same analyses.

\subsection{Initial State and Spin-Up}

The atmosphere starts from the GFS analysis of 1~October 2021. The particles
start as a uniform background of $10^7$ particles per kg of air, which consist
of sulfate, ammonium and organic matter and have a geometric mean diameter of
100~nm. The gases start from clean mixing ratios that are uniform in space. The
aerosol of 2022 is therefore the result of the emissions and processes in
MPAS-PartMC, and we do not use aerosol fields from any other model. The
tropospheric aerosol has a lifetime of about a week, so three months of spin-up
are many lifetimes in most of the troposphere. In Section~\ref{sec:spinup} we
use the records of the particles to determine how much of the initial aerosol
remains.

\subsection{Anthropogenic and Fire Emissions}

Anthropogenic emissions of BC, organic carbon, $\chem{SO_2}$,
$\chem{NO_\mathit{x}}$, $\chem{NH_3}$, CO and non-methane volatile organic
compounds are taken from the monthly EDGAR v8.1 inventory for 2022 on a
0.1$^\circ$ grid \cite{EDGAR81,crippa2020temporal}. Every box of the inventory
is assigned to the column whose center is nearest, which conserves the global
totals. The seasonal cycle matters because residential heating peaks in winter,
when the Arctic haze builds up. The monthly values are interpolated linearly in
time between the middles of the months. The spin-up months of 2021 use the
emissions of the same months of 2022. The emissions have no weekly or diurnal
cycle. We expect this to matter mainly for the nitrogen species, since
\citeA{deMeij2006} found in a test over Europe that these cycles matter for
$\chem{NO_\mathit{x}}$, $\chem{NH_3}$ and nitrate, but have little effect on
sulfate, BC and primary organic matter. $\chem{NO_\mathit{x}}$ is emitted as
90\% NO and 10\% $\chem{NO_2}$ by moles, and the volatile organic compounds are
distributed over the lumped species of CBM-Z in fixed proportions that are
typical of urban emissions.

The monthly emissions of EDGAR are given for eight sectors, one of which is
transport. The annual emissions of EDGAR divide transport further, and we use
these to split the monthly transport emissions in each box of the inventory
into road and other surface transport, shipping, and aviation. Aviation
consists of takeoff and landing, climb and descent, and cruise, which are
emitted at heights of 0 to 1~km, 1 to 9~km and 9 to 12~km, close to the heights
that EDGAR assumes \cite{Crippa2018}. Emissions of surface transport, shipping,
agriculture and waste enter the lowest two layers. Power plants, industry, fuel
exploitation and buildings are emitted over the vertical profiles of
\citeA{bieser2011vertical} for their sector, as tabulated by
\citeA{mailler2013vertical}. We use these profiles because emitting the
$\chem{SO_2}$ of tall stacks at the surface would overestimate surface
concentrations and dry deposition near the sources.

For the particles, we combine the sectors into six sources, which are
transport including aviation, energy and industry, fuel exploitation,
buildings, shipping, and agriculture and waste. The size of the emitted particles
depends on their source, and we store the source with each particle
(Section~\ref{sec:emissions}). In 2022 the anthropogenic sources emit 4.7~Tg of BC and 16.2~Tg
of primary organic matter.

Fire emissions are taken from the daily QFED v2.6r1 inventory
\cite{Darmenov2015}. We use daily values because fires are episodic, and a
monthly mean would spread a plume of a few days over a month. Particles and
gases from fires are emitted over the height ranges that \citeA{Dentener2006}
recommend, which are 0 to 1~km within 30$^\circ$ of the equator, 0 to 2~km
between 30$^\circ$ and 50$^\circ$, and 0 to 3~km poleward of 50$^\circ$. These
profiles were used by most of the AeroCom models that we compare with. Fires
emit 3.7~Tg of BC and 46.2~Tg of primary organic matter in 2022, which is 70\%
of the carbonaceous particle mass emitted.

\subsection{Sulfur Sources}

EDGAR has no volcanic $\chem{SO_2}$, but volcanoes are a major source of
sulfate in large remote regions. Passive degassing is taken from the
satellite catalogue of point sources \cite{fioletov2023catalogue,msaqso2l4v2},
which gives the annual emission of each degassing volcano. Eruptions are
taken from the daily eruption database of
\citeA{carn2017volcanic} \cite{msvolso2l4v4}. Each eruption emits on its day,
and its $\chem{SO_2}$ is subtracted from the annual value of the volcano in
the catalogue. Following \citeA{Dentener2006}, degassing is emitted over the
upper third of the height of the volcano and eruptions over the upper third
of the plume. Volcanoes emit 8.7~Tg of sulfur in 2022. This includes the
eruption of Mauna Loa in November and December. The same catalogue shows
anthropogenic sources that EDGAR lacks or underestimates, of which the
largest are the smelters of Norilsk. The 27 sources with the largest
shortfalls, 4.4~Tg of $\chem{SO_2}$ per year in total, are added to the
power plants.

Dimethyl sulfide is emitted from the seawater climatology of
\citeA{Hulswar2022} with the transfer velocity of \citeA{Nightingale2000}
and the Schmidt number of \citeA{Saltzman1993}, scaled by the fraction of open water. It is oxidized by the marine mechanism
of CBM-Z \cite{Zaveri1999}, which produces $\chem{SO_2}$, sulfuric acid and
methanesulfonic acid. The emission in 2022 is 26.9~Tg of sulfur, close to the
27.1~Tg that \citeA{Hulswar2022} compute from the same climatology. The total
sulfur emission in 2022 is 81.5~Tg, of which 45.9~Tg is from anthropogenic
sources and fires.

The dry deposition velocity of $\chem{SO_2}$ depends on the surface, as
prescribed by \citeA{rotstayn2002sulfur}. It is $0.8\unit{cm\,s^{-1}}$ over the
sea, vegetation and melting snow, $0.2\unit{cm\,s^{-1}}$ over bare soil and
$0.1\unit{cm\,s^{-1}}$ over frozen snow and ice, weighted by the fractions of
each surface in the column. We distinguish the surfaces because a single
velocity would deposit too little over the oceans and too much over the snow of
the Arctic winter. The other gases are deposited with one prescribed velocity
each. For example, the velocity is $2\unit{cm\,s^{-1}}$ for nitric acid,
$1\unit{cm\,s^{-1}}$ for ammonia and $0.4\unit{cm\,s^{-1}}$ for ozone. These
velocities are round numbers and do not come from a deposition scheme.

\subsection{Natural Aerosol and Gases}
\label{sec:natural}

Sea salt is emitted over open water with the number flux of
\citeA{Gong2003}, which is proportional to the 10~m wind speed to the power
3.41. The emission in 2022 is 3,970~Tg.

Mineral dust is emitted with the scheme of \citeA{TegenFung1994}, on which the
scheme of the GOCART model is based \cite{Ginoux2001}. The flux depends on the
10~m wind speed above a threshold of $6.5\unit{m\,s^{-1}}$. We scale it by
the fraction of the column that is barren land plus a quarter of the fraction
that is open shrubland, and snow-covered land does not emit. The constant of
proportionality was set so that the flux, evaluated with the 10~m winds of
the MERRA-2 reanalysis \cite{Gelaro2017,Randles2017}, gives the dust emission of MERRA-2 in 2022,
which is 1,630~Tg. The winds of our simulation, however, give a larger emission,
2,180~Tg. This is close to the 2,150~Tg of dust that MERRA-2 removes from the
atmosphere in 2022, which is more than it emits because its assimilation of
aerosol optical depth adds dust. We therefore did not adjust the constant.

Emissions of isoprene and monoterpenes are calculated with emission factors
for each type of land cover. The factors are approximate values based on
MEGAN2.1 \cite{Guenther2012}, scaled in advance to give about 440~Tg of
carbon as isoprene and 130~Tg of carbon as monoterpenes per year. The emission of isoprene also
depends on temperature and light, and that of monoterpenes increases
exponentially with temperature, both as in \citeA{Guenther1993}. The emissions in 2022 are
364~Tg of carbon as isoprene and 172~Tg of carbon as monoterpenes. Soil NO is
the offline field of \citeA{hudman2012soilnox} for 2022 as monthly means,
without its fertilizer part, which the agriculture sector of EDGAR contains.
Lightning NO follows CAM-chem \cite{Emmons2020}. The flash rate depends on
the height of the convective cloud top \cite{price1992lightning}, the NO
yield per flash is that of \citeA{price1997lightning}, and the NO is
distributed over the profiles of \citeA{pickering1998lnox}. The production
was scaled in a test to the 5~Tg of nitrogen per year of
\citeA{schumann2007lnox}, which gives 4.3~Tg in our simulation of 2022.

\subsection{Oxidants}

$\chem{O_3}$ and $\chem{H_2O_2}$ are relaxed at all levels, with a time scale
of 2~days, toward the monthly means of the CAMS reanalysis \cite{Inness2019}
for each month of 2022, interpolated in time between the middles of the months.
The relaxation is needed because the gas-phase chemistry of our model uses simplified
emissions and starts from a clean state, so the oxidants that produce sulfate would
otherwise drift. Global aerosol models without full
gas-phase chemistry prescribe monthly oxidant fields for the same reason
\cite<e.g.,>{Stier2005}, whereas models such as CAM-chem compute the oxidants
with detailed chemistry \cite{Emmons2020}. The hydroxyl radical is computed by
CBM-Z.

\subsection{Wet Removal Parameters}
\label{sec:wetparams}

A particle is removed in cloud if its critical supersaturation is below 0.2\%
in grid-scale cloud, as for the sulfate production in cloud water
(Section~\ref{sec:aqueous}), and below 0.5\% in convective updrafts. Air rises
faster in convective updrafts than in grid-scale cloud and reaches higher
supersaturations, so smaller and less hygroscopic particles activate there
\cite{Seinfeld2006}. Our threshold of 0.5\% is consistent with cloud models,
which suggest supersaturations of a few tenths of a percent or more above the
base of convective clouds. For comparison, \citeA{wang2013remote} prescribe
0.3\% there in CAM5. Within this range, we chose the value with the help of short test
simulations (Section~\ref{sec:aerosol}).

For the in-cloud removal of gases, we prescribe the share of each gas that is
dissolved in the cloud water. Nitric acid, sulfuric acid, hydrogen peroxide
and methanesulfonic acid are very soluble, and we assume that they dissolve
completely. The share of $\chem{SO_2}$ is 0.03, which is a typical value from
Henry's law and the dissociation of dissolved $\chem{SO_2}$ at a pH of 4.5 to
5 \cite{Seinfeld2006}. Most of the dissolved
$\chem{SO_2}$ is oxidized to sulfate by the aqueous chemistry before it can
be rained out. The share of ammonia is 0.5. This is too low for clouds of
this acidity, in which nearly all of the ammonia dissolves, so our model
removes too little ammonia gas in precipitation.

%% file: sec_aerosol.tex
\section{The Simulated Aerosol in 2022}
\label{sec:aerosol}

In this section we compare the simulated aerosol with other global models, a
reanalysis and measurements. The particle-resolved results of
Section~\ref{sec:mixing} depend on this aerosol, so we need to know where it is
realistic and where it is not.

We use three model references. The first is the multi-model statistics of
AeroCom phase~III \cite{Gliss2021,bian2017nitrate}, which describe models
with emissions of 2010 and 2008. The second is the CAM-chem simulation of
2022 that is distributed for use as boundary conditions
\cite{tilmes2022camchembc,Emmons2020}. It is a modal model with nudged
meteorology, so it has the same year and the same weather as our simulation. The
third is the MERRA-2 reanalysis \cite{Gelaro2017,Randles2017}, which
assimilates aerosol optical depth. The assimilation corrects the column but
adds and removes mass without a source or sink, so we use the burdens and the
surface concentrations of MERRA-2 and not its budget terms. We multiply its
organic carbon by 1.4 to obtain organic matter.

We also compare the simulation with five sets of measurements: the surface
concentrations of four filter networks (Section~\ref{sec:networks}), the
number size distributions at 18 stations and on the flights of the Atmospheric
Tomography Mission (ATom) (Section~\ref{sec:size}), the
optical depth of the AERONET sun photometers (Section~\ref{sec:aod}), the
vertical profiles of BC from the same flights
(Section~\ref{sec:bcprofile}) and the surface sulfate at two Arctic stations
(Section~\ref{sec:sulfate}).
Some of these instruments sample only a part of the size range of the aerosol.
We know the size of every simulated particle, so we compare each measurement
with the part of the simulated aerosol that the instrument samples.

The statistics are the normalized mean bias,
$\mathrm{NMB} = \sum_i (m_i - o_i) / \sum_i o_i$ for model values $m_i$ and
observations $o_i$, and the Pearson correlation $R$, as in the evaluation of
the AeroCom models \cite{Gliss2021}.

There is no general rule for how close the agreement should be, so we need a way to judge
the differences. For the comparisons with the model references, we use the
differences among the references themselves. The BC burdens of CAM-chem and
MERRA-2, for example, differ by almost a factor of three, whereas their sulfate
burdens agree within 3\%. A difference of 50\% therefore means little for BC,
but it is large for sulfate. For the measurements, we use the errors that other
global models have at the same kind of sites. Models can also share an error, so
a value outside their range is not necessarily wrong.

We did not use the measurements to tune MPAS-PartMC. The three model references, however,
also guided its configuration. The dust
emission was scaled to that of MERRA-2 (Section~\ref{sec:natural}). In short
test simulations we compared the sulfate with CAM-chem and the lifetimes of
the carbonaceous aerosol with the AeroCom models. Based on these tests, we left sulfate production out of convective clouds, and
we chose the hygroscopicity of primary organic matter and the activation
threshold in convective updrafts.

\subsection{Spin-Up and Seasonal Cycle}
\label{sec:spinup}

\begin{figure}
\noindent\includegraphics{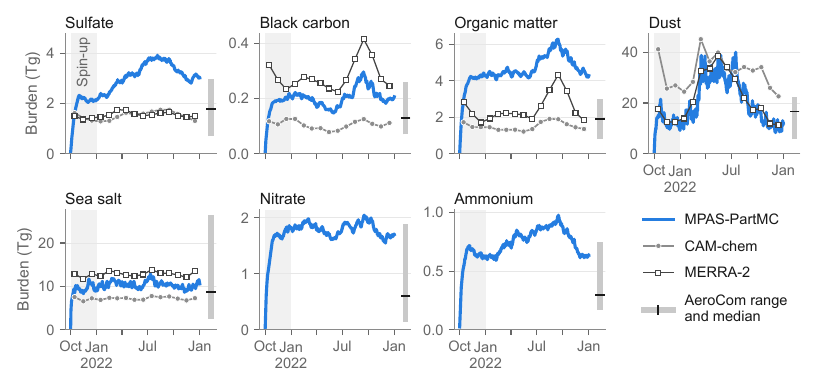}
\caption{Global burdens in our simulation, compared with CAM-chem, MERRA-2 and
the AeroCom models (range and median of their annual means). The spin-up of
three months is sufficient for all species except sulfate, which continues to
increase in 2022. The burdens are within or close to the range of the
references, except for sulfate and organic matter, which are too high.}
\label{fig:series}
\end{figure}

Figure~\ref{fig:series} shows the global burdens from the clean start on
1~October 2021 to the end of 2022. The burdens of the primary species and of
sea salt reach their seasonal range within the first month. BC and
organic matter peak in August and September, when the fires of the southern
tropics are most active. Dust peaks from March to July. CAM-chem and MERRA-2
have the same seasonal timing, except that dust stays high until October in
CAM-chem.

By the end of the spin-up period on 1~January 2022, the initial aerosol
particles make up just 0.6\% of the particle number. They contain 0.7\% of the
dry mass, 3\% of the sulfate and 0.01\% of the BC. The tropospheric aerosol
therefore comes almost entirely from the emissions and chemistry of our simulation.

Sulfate, however, continues to increase through 2022. Its burden in December
2022 is 44\% higher than in December 2021, whereas the two Decembers differ by
1\% in CAM-chem and by 4\% in MERRA-2. The increase occurs well above the
surface, since the global mean sulfate concentration in the lowest layer stays
between 0.91 and 1.02\unit{\mu g\,m^{-3}} throughout 2022, while the sulfate
above 5~km doubles from 0.80 to 1.56~Tg between the two Decembers. We discuss
the reasons in Section~\ref{sec:sulfate}.

\subsection{Global Budgets}
\label{sec:budgets}

Table~\ref{tab:budget} gives the budgets of 2022. The lifetime is the mean
burden divided by the total removal. The burdens of BC, nitrate, sea salt and
dust are within the range of the AeroCom models. Those of sulfate and ammonium
are slightly above the range, and that of organic matter is well above it.

For sea salt and dust, the lifetimes are also within the AeroCom range. The sea
salt burden lies between those of CAM-chem and MERRA-2. The dust burden is close
to that of MERRA-2, as we expect, because our emission is close to the amount of dust that
MERRA-2 removes (Section~\ref{sec:natural}).
Dust is removed mostly by dry deposition and settling, whereas sea salt is removed mostly by
wet removal.

Our BC burden also lies between those of CAM-chem and MERRA-2. Our BC lifetime
of 8.9~days is near the upper end of the AeroCom range (2.9 to 9.6~days), and
it is probably too long, because our simulation has too much BC aloft
(Section~\ref{sec:bcprofile}). There are two likely reasons. The first is that we emit
BC in particles that contain only BC and primary organic matter, which
grid-scale clouds do not remove until condensation or coagulation has lowered
their critical supersaturation below 0.2\% (Section~\ref{sec:removal}).
\citeA{Gliss2021} note that the BC lifetime fell between the AeroCom phases as the models moved to internally mixed BC, which is removed more efficiently. The second
reason is that our model probably removes too little BC in convective updrafts
(Section~\ref{sec:bcprofile}).

The organic aerosol burden of 4.8~Tg is probably too high. It is higher than in
all of the AeroCom models (0.8 to 3.0~Tg) and almost twice that of MERRA-2. The
source of 159~Tg per year is within the AeroCom range (48 to 246~Tg per year),
so the high burden comes mostly from the long lifetime of 11~days, compared
with 3.4 to 9.3~days in AeroCom. The excess is aloft, as we can see from the
lowest layer, where organic matter agrees with MERRA-2
(Section~\ref{sec:maps}). Half of the secondary organic aerosol is above 5~km,
where removal is slow.

The sulfate burden is clearly too high. It is twice that of CAM-chem and
MERRA-2, which agree with each other. We discuss the reasons in
Section~\ref{sec:sulfate}.

The nitrate burden is near the top of the range of the nine AeroCom models with
nitrate \cite{bian2017nitrate}. These models differ by more than a factor of
ten, so the burden alone says little about how realistic our nitrate is. In the
column, 82\% of the nitrate mass is in particles larger than 1~$\mu$m, on sea
salt and dust, where nitric acid displaces chloride and carbonate. In the
AeroCom models that compute the mass transfer to coarse particles dynamically,
this share is 40 to 60\%, so our simulation may have too much coarse nitrate.

\begin{table}
\caption{Global aerosol budgets of 2022. ``Removal'' is the sum of dry
deposition and wet removal, and ``Wet'' is the share of wet removal. The
AeroCom values are medians, with the range of the models in parentheses.}
\label{tab:budget}
\centering\small\setlength{\tabcolsep}{4pt}
\begin{tabular}{lcccccccc}
\hline
 & \multicolumn{4}{c}{MPAS-PartMC} & \multicolumn{2}{c}{AeroCom} & CAM-chem & MERRA-2 \\
Species & Burden & Removal & Wet & Lifetime & burden & lifetime & burden & burden \\
 & (Tg) & (Tg yr$^{-1}$) & (\%) & (days) & (Tg) & (days) & (Tg) & (Tg) \\
\hline
BC & 0.206 & 8.5 & 78 & 8.9 & 0.13 (0.07--0.26) & 5.5 & 0.10 & 0.28 \\
Primary organic & 1.61 & 62.5 & 83 & 9.4 & & & 0.50 & \\
Secondary organic & 3.21 & 96.4 & 89 & 12.2 & & & 1.00 & \\
Organic, total & 4.82 & 158.9 & 86 & 11.1 & 1.9 (0.8--3.0) & 6.0 & 1.50 & 2.55 \\
Sulfate & 3.16 & 142.9 & 91 & 8.1 & 1.8 (0.7--3.0) & 4.9 & 1.54 & 1.58 \\
Nitrate & 1.80 & 102.8 & 79 & 6.4 & 0.60 (0.14--1.88) & 3.9 & & \\
Ammonium & 0.77 & 33.5 & 88 & 8.4 & 0.30 (0.17--0.75) & & & \\
Sea salt & 10.4 & 3,924 & 61 & 0.97 & 8.7 (2.5--26.4) & 0.56 & 7.2 & 12.9 \\
Dust & 21.6 & 2,178 & 38 & 3.6 & 16.6 (5.7--22.3) & 3.7 & 32.5 & 23.6 \\
\hline
\end{tabular}
\end{table}

\subsection{Spatial Distributions}
\label{sec:maps}

\begin{figure}
\noindent\includegraphics{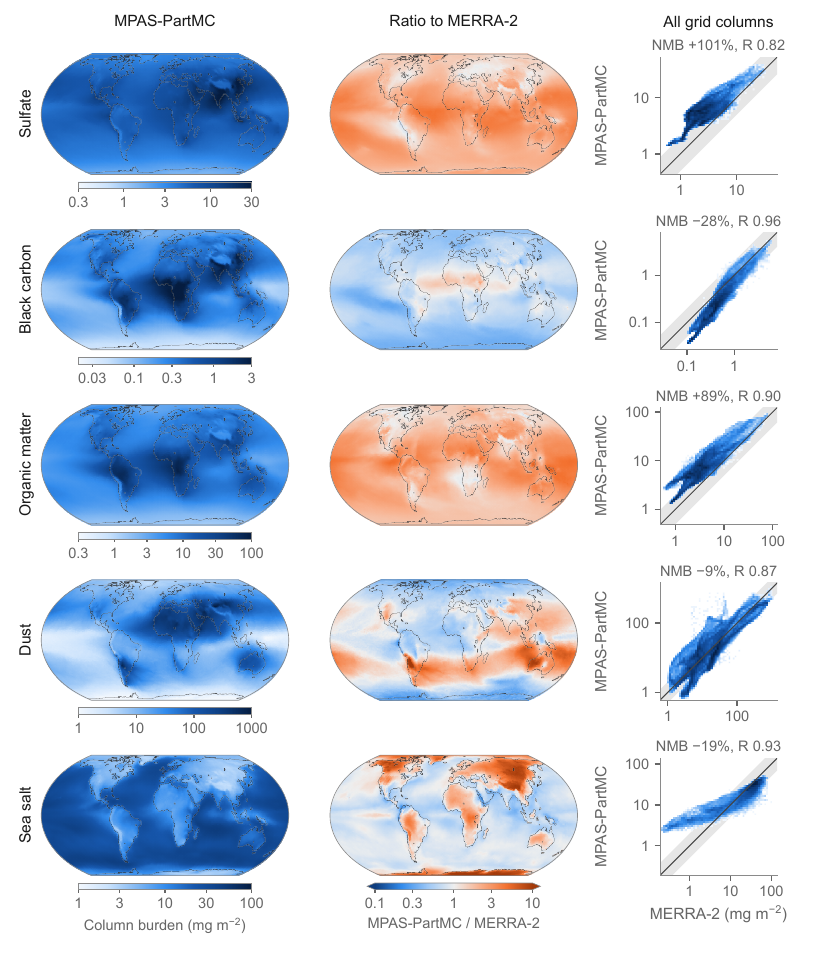}
\caption{Annual mean column burdens in 2022, compared with MERRA-2. The spatial
patterns agree well, but the burdens of sulfate and organic matter are about
twice as high as in MERRA-2. $R$ is the correlation between the logarithms of
the burdens, and the gray band marks a factor of two.}
\label{fig:burdens}
\end{figure}

Figure~\ref{fig:burdens} compares the column burdens with those of MERRA-2. The spatial patterns agree well for all five species. The global burdens of BC,
dust and sea salt are 9 to 28\% lower than in MERRA-2, which is less than the
differences between MERRA-2 and CAM-chem. Our simulation has more
dust over Australia and southern South America, and its sea salt reaches farther
into the interior of the continents.

Sulfate and organic matter, in contrast, are about twice as high as in MERRA-2. The excess is
largest over the tropics, and it is mostly aloft. In the lowest layer, the
global mean of organic matter is nearly the same as in MERRA-2, and sulfate is
only 18\% higher. In our simulation the other species also have a larger share
of their mass aloft than in MERRA-2, and their concentrations in the lowest
layer are 26 to 51\% lower. For BC, however, the measurements in the United States and
Europe do not show such a deficit (Section~\ref{sec:networks}).

MERRA-2 alone would not be enough to judge our sulfate, because it does not include
nitrate or aerosol thermodynamics and its sulfate is constrained by the assimilated
optical depth. However, CAM-chem has the same sulfate burden, and the measurements in the
next two sections also show that we have too much sulfate.

\subsection{Surface Concentrations at Measurement Networks}
\label{sec:networks}

We compare the concentrations in the lowest layer with filter measurements
from four networks in 2022: IMPROVE \cite{Malm1994} and the Clean Air Status
and Trends Network (CASTNET) \cite{Clarke1997} in the United States, EMEP in
Europe \cite{Torseth2012}, and the rural and remote sites of the Acid
Deposition Monitoring Network in East Asia (EANET) \cite{Ohizumi2023}. We do
not use urban sites, because a 120-km grid cell cannot represent them. For each
site we take the monthly means of the grid cell that contains it, and we
compute the statistics from the monthly pairs. IMPROVE and some of the EMEP
sites collect only particles below a certain aerodynamic diameter, so for these
sites we use the simulated mass below the same diameter, taking the water in
the particles into account. We obtain the share of the mass below this diameter from snapshots of all computational particles,
which we saved every ten days, as a seasonal mean over the site's grid cell and
its six neighbors. We compare measured elemental
carbon with the simulated BC. For organic carbon, we divide the simulated
organic matter by 1.8, the ratio that IMPROVE uses for rural sites
\cite{Pitchford2007}. This is larger than the 1.4 of the emissions, because
organic matter takes up oxygen as it ages.

\begin{figure}
\noindent\includegraphics{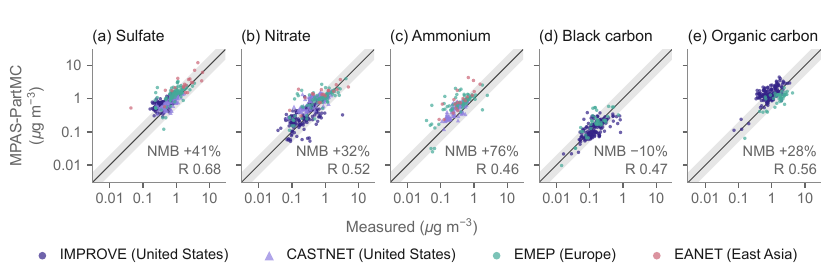}
\caption{Annual mean surface concentrations at the sites of four measurement
networks in 2022. BC has the smallest bias, whereas sulfate, nitrate and
ammonium are too high. NMB is the normalized mean bias, and the gray band marks
a factor of two.}
\label{fig:evalsurface}
\end{figure}

Figure~\ref{fig:evalsurface} shows the annual means at the sites. For all
species except nitrate, more than half of the simulated monthly values are
within a factor of two of the measurements. The share is highest for BC, with
77\%, and lowest for nitrate, with 47\%.

Most of these errors are similar to those of other global models. We can
see this from the comparison by \citeA{bian2017nitrate} of the monthly means of
nine AeroCom models with CASTNET, EMEP and EANET for 2008. Our biases for
sulfate, nitrate and ammonium are within the range of these models at all three
networks, except for sulfate and ammonium in East Asia, which are above it. Our
correlations are mostly within or above their range.

BC agrees best with the measurements. Its bias is $-10\%$ at 187 sites in the
United States and Europe. This is a good result for a global model. On average
over the sites, the ratio of simulated to measured BC is 1.0 in the United
States and 1.4 in Europe, whereas an earlier generation of AeroCom models had
median ratios of 1.2 and 2.2, and single models had ratios from 0.3 to 10
\cite{Koch2009}. The BC near the surface is therefore realistic, in contrast to the BC aloft
(Section~\ref{sec:bcprofile}).

Sulfate is 41\% too high, with a correlation of 0.68. Errors of this size are
common, but most of the nine AeroCom models have too little sulfate at these
networks, not too much. Our excess occurs in summer. In January the simulated
and measured means over the sites are nearly the same (0.68 and
0.67~$\mu$g~m$^{-3}$), but in July they are 1.63 and 0.99~$\mu$g~m$^{-3}$. The
excess therefore grows with the photochemical production of sulfate. Ammonium
is 76\% too high, which is a large error even in comparison with other models.
Only one of the nine models has a higher bias at CASTNET and EMEP, and none has
at EANET. The excess of ammonium is consistent with that of sulfate and
nitrate.

Nitrate is 32\% too high, with a correlation of 0.52. This is well within the
errors of the nine models, whose biases for nitrate range from $-66\%$ to
$+154\%$ at the three networks. Our bias is $+15\%$
compared with IMPROVE, which samples only the fine particles, and $+57\%$
compared with CASTNET, which has no size cut, so our simulation probably has
too much coarse nitrate. The seasonal cycle is also too weak. Averaged over the
sites, nitrate agrees with the measurements in winter, but in summer it is
1.9 times the measured value.

Organic carbon is 60\% too high at the IMPROVE sites and 37\% too low at the
EMEP sites. The AeroCom models also have large errors for organic carbon. For
example, at remote stations their mean relative errors range from $-61\%$ to
$+129\%$ \cite{Tsigaridis2014}. By the same measure, our simulation has $-30\%$
in Europe and $+81\%$ in the United States, which is near the upper end of that
range. The excess in the United States is largest from July to September, when
there are many fires and the production of secondary organic aerosol is also
largest. The excess could therefore come from the fires or from the secondary
organic aerosol, and the measured organic carbon does not show which.

\subsection{Number Size Distributions and Cloud Condensation Nuclei}
\label{sec:size}

The filter networks measure mass, which is mostly in the larger particles. The
number of particles and of CCN also depends on the smaller ones, so we also evaluate
the number size distribution, using two sets of measurements. The first is from 18
background stations in 2022, and is available from the EBAS
database \cite{Torseth2012}. Of these stations, 15 are in Europe, and the others are
Anmyeon-do in Korea, Zeppelin on Svalbard, and Troll in Antarctica. The second is from
the ATom aircraft, which flew over the remote Pacific and Atlantic between 2016 and 2018 and
measured from near the surface to 12~km \cite{Brock2019,atom_aerosol_v2}.
For the stations, we average the particle snapshots over the station's grid cell and its
neighbors, in the layer at the height of the station. For the flights, we use the
snapshots from the same calendar months of 2022, at the positions of the aircraft, and
average over five latitude bands of each ocean. We compare only particles larger than
10~nm, because most of the instruments at the stations do not measure much smaller ones.

\begin{figure}
\noindent\includegraphics{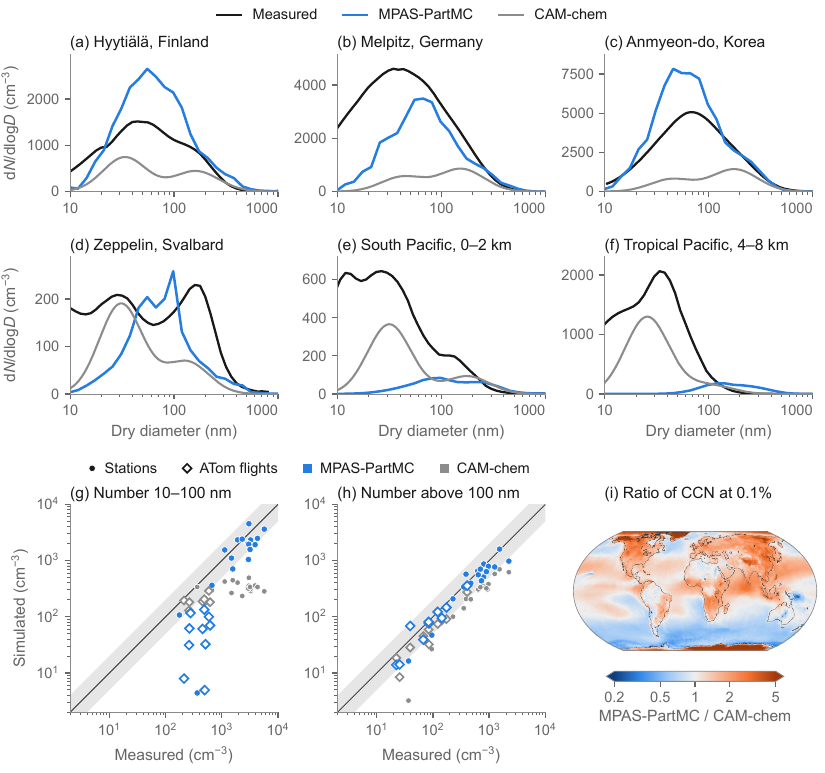}
\caption{Number size distributions and CCN. (a--d) Mean
size distributions at four stations in 2022. (e, f) Mean size distributions along the ATom flights over the
Pacific, between 20 and 60$^\circ$S and between 20$^\circ$S and 20$^\circ$N. Our simulation has almost no particles smaller than
30~nm there. (g, h) Number of particles between 10 and 100~nm and larger than 100~nm, at 18 stations and in ten ocean
regions of the ATom flights below 2~km. The gray band marks a factor
of two. (i) Ratio of the CCN concentration near the surface in 2022 at a supersaturation of 0.1\% in our simulation to
that in CAM-chem.}
\label{fig:evalsize}
\end{figure}

Near the surface, the simulated number of particles large enough to act as CCN is mostly
close to the measured one, both at the stations and over the oceans
(Figure~\ref{fig:evalsize}a--d,h). The number of particles larger than 100~nm has a bias
of $-21\%$ at the stations and $-13\%$ over the oceans below 2~km, and it is within a
factor of two at 15 of the 18 stations and in all ten ocean regions. At the other three
stations, Ispra in Italy, Zeppelin and Troll, our simulation has slightly less than half of the measured
number. At Zeppelin this is consistent with the missing Arctic haze
(Section~\ref{sec:sulfate}), and the AeroCom models also have too few particles in the
Arctic \cite{Mann2014}.

CAM-chem has fewer
particles larger than 100~nm than our simulation, with biases of $-58\%$ at the stations and $-39\%$ over the oceans. However, it represents the
differences between the stations better, with a correlation of 0.90, compared with 0.81
for our simulation. Our errors at the stations are similar to those of other global
models. On average over 14 models and nine stations, \citeA{Fanourgakis2019} found
biases of $-24\%$ for particles larger than 50~nm and $-35\%$ for those larger than
120~nm. Our bias for particles larger than 50~nm is $-13\%$, and their number is within a factor
of two at 17 of the 18 stations.

For smaller particles, the agreement depends on the distance from the emissions
(Figure~\ref{fig:evalsize}g). Between 10 and 100~nm, our simulation is within a factor
of two of the measurements at 13 of the 18 stations, because many particles of these
sizes are emitted over the continents. Over the oceans, in contrast, it has too few of
them in all ten regions, with a bias of $-85\%$. We expect this, because
MPAS-PartMC does not include new particle formation, and all of its particles are
emitted. \citeA{Williamson2019} showed that many small particles form in
the tropical upper troposphere and grow as they descend, so that they become a source of
CCN in the lower troposphere. The measured size distributions over the oceans
have a maximum near 30~nm, which is absent from our simulation
(Figure~\ref{fig:evalsize}e,f), and the same is true at Troll. Between 10 and 30~nm, our
simulation has 40\% of the measured number at the stations, but only 3\% over the
oceans below 2~km and less than 1\% above.

CAM-chem has the opposite pattern. It includes new particle formation and has the
maximum near 30~nm over the oceans, although with fewer particles than measured, so its bias
between 10 and 100~nm is smaller there, at $-55\%$. At the stations, however, its bias is $-87\%$. It has only
100 to 500~cm$^{-3}$ of these particles at every station, whereas the measured number varies from 180 to
5,700~cm$^{-3}$.

Aloft, our simulation has too many large particles. Over the oceans it has 1.9 times the
measured number of particles larger than 100~nm between 4 and 8~km, and 2.2 times between
8 and 12~km, whereas CAM-chem is within about 20\% of the measurements on average. Our
excess is consistent with the excess of BC and sulfate at these heights
(Sections~\ref{sec:bcprofile} and~\ref{sec:sulfate}).

These errors in the size distribution also lead to errors in the CCN, because the CCN
concentration at a given supersaturation is approximately the number of particles above a
certain size. This size is about 100~nm at a supersaturation of 0.2\%, and larger at lower
supersaturations. We compare our CCN with direct measurements at three
stations in EBAS in 2022, and with the CCN over the oceans that \citeA{Brock2021} calculated
from the sizes and the composition measured by ATom. At 0.1\%, where only the larger
particles activate, our CCN are close to these values near the surface outside the
Arctic. The mean from May to October at Hyyti\"al\"a in Finland is 133~cm$^{-3}$,
compared with 159~cm$^{-3}$ in the measurements, and the bias over the oceans below 2~km is
$-12\%$. CAM-chem has fewer CCN in both cases, with 87~cm$^{-3}$ at Hyyti\"al\"a and a bias
of $-34\%$ over the oceans. At Zeppelin from January to March, both models have far
too few. The measured mean is 106~cm$^{-3}$, and it is 23~cm$^{-3}$ in our simulation and
14~cm$^{-3}$ in CAM-chem. Aloft we have far too many CCN, with 3 times the
measured concentration between 4 and 8~km and more than 6 times between 8 and 12~km,
whereas CAM-chem has too few.

At higher supersaturations smaller particles also activate, and our simulation has too few CCN because
these particles are missing. At 1\%, it has less than half of the measured CCN over the
oceans below 2~km. Similarly, at Cape Grim in Tasmania the measured mean at 0.5\% is
300~cm$^{-3}$, and our simulation has only 283~cm$^{-3}$ even at 1\%.

Finally, we compare the CCN near the surface with CAM-chem over the whole globe, at 0.1\%
(Figure~\ref{fig:evalsize}i). The two models are within a factor of two of each other over
84\% of the area, and our global mean is 35\% higher (123 and 91~cm$^{-3}$). Our simulation
has more CCN over most of the continents, and 2.4 times as many over East Asia. This is
consistent with our larger burdens of sulfate and organic matter, but also with the low
particle number of CAM-chem at the stations. Over the Southern Ocean, in contrast, our simulation has 41\% fewer
CCN than CAM-chem, which is consistent with the missing new particle formation. The ATom
flights also suggest that our CCN are too low in this part of the world. South of 20$^\circ$S and below 2~km, our simulation
has 21\% fewer CCN than ATom on average, whereas CAM-chem agrees with it.

\subsection{Aerosol Optical Depth}
\label{sec:aod}

We compute the aerosol optical depth (AOD) of our simulation from the particles
in the 36 particle snapshots of 2022, together with the radiative effect of
Section~\ref{sec:dre}. Its global mean at 550~nm is 0.255. This is clearly too high, because the
references agree closely with each other. The 2022 mean is 0.139 in MERRA-2 and
0.136 in CAM-chem, and the median of the AeroCom models is 0.13
\cite{Gliss2021}.

We compare the AOD with the AERONET sun photometers \cite{giles2019aeronet}
following \citeA{Gliss2021}, without the sites above 1,000~m.
Because the meteorology is nudged, we can compare our simulation with
measurements from the same days. We match each snapshot with the daily means of
the day before and the day after it, and we use the 349 sites that have a match
for at least 8 of the 36 snapshots.

\begin{figure}
\noindent\includegraphics{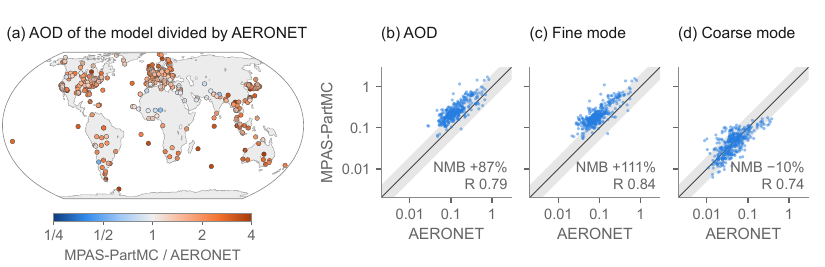}
\caption{Aerosol optical depth at 550~nm at the AERONET sites in 2022. The
simulated optical depth is too high, and the excess is in the fine
mode. NMB is the normalized mean bias, and the gray band marks a factor of
two.}
\label{fig:evalaod}
\end{figure}

The normalized mean bias of the AOD is $+87\%$, and the correlation of the site
means is 0.79 (Figure~\ref{fig:evalaod}). For comparison, the median of the
AeroCom models has a bias of $-21\%$ and a correlation of 0.88
\cite{Gliss2021}. The simulated AOD is too high at almost all sites outside the
dust belt, whereas at the 22 sites in North Africa and the Middle East the bias
is only $+10\%$.

The AERONET spectral retrieval separates the AOD into a fine and a coarse mode.
We split the simulated AOD at a dry diameter of 1~$\mu$m, which is similar to
the AERONET split but not identical. The coarse mode has a bias of $-10\%$,
compared with $-46\%$ for the median of the AeroCom models, so our simulation
represents the column dust and sea salt well. The excess is therefore in the fine
mode, which has a bias of $+111\%$. This is consistent with the burdens of sulfate
and organic aerosol, which are about twice those of the references
(Table~\ref{tab:budget}), and with the water taken up by the sulfate. The high
fine-mode AOD is the main deficiency of the simulated aerosol, and it also
affects the radiative effect in Section~\ref{sec:dre}.

\subsection{Vertical Profiles of Black Carbon}
\label{sec:bcprofile}

Global models have long had difficulty with the vertical distribution of BC.
For example, over the remote oceans the AeroCom phase~II models had about 3
times as much BC as aircraft measured below 500~hPa, and about 17 times as much
near 200~hPa \cite{Schwarz2013}. We compare our simulation with the ATom
flights, which measured refractory BC with a single-particle soot photometer from near
the surface to 12~km, over the Pacific and the Atlantic in all seasons
\cite{Katich2018}. The flights took place in different years from our
simulation, so we sample the simulated monthly mean of the same calendar month
at the position of the aircraft. We then average the measurements and the
simulation in the same way, in five latitude bands of each ocean.

The photometer detects BC cores with diameters between about 90 and 550~nm. We
therefore follow \citeA{Reddington2013} and compare its measurements with the
simulated BC in cores of the same sizes, using the particle snapshots to find
the share of the BC in this range. The archived measurements of each flight were
scaled up to account for BC outside this range, by factors between 1.00 and
1.20. We divide each flight by its own factor to recover the measured mass.

\begin{figure}
\noindent\includegraphics{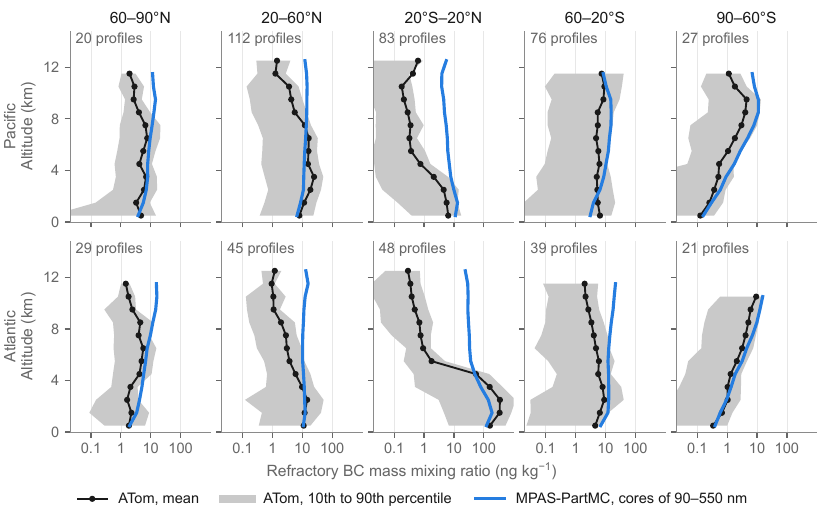}
\caption{Vertical profiles of BC over the Pacific and the Atlantic, compared
with the aircraft measurements of ATom. On average the simulation
agrees with the measurements below 4~km, but it has too much BC above, and the excess
grows with height.}
\label{fig:bcprofile}
\end{figure}

On average our simulation agrees with the measurements below 4~km, but it
has too much BC above, and the excess grows with height
(Figure~\ref{fig:bcprofile}). The median ratio of simulated to measured BC over
the ten regions is 1.1 below 4~km, 2.4 between 4 and 8~km and 5 between 8 and
12~km, with the largest ratios in the tropics. Other comparisons with these
measurements use the total BC \cite<e.g.,>{Lund2018}, for which our median
ratios are 2.4, 3.9 and 9. The excess aloft is a clear error, although the AeroCom models of a decade ago
had a similar one. It is consistent with the long BC lifetime in our simulation
(Section~\ref{sec:budgets}).

The simulated BC cores are also too small. Only about half of the simulated BC
over the oceans is in cores between 90 and 550~nm, compared with about 93\% in
the fits to the measurements. This is probably because the particles are too
small when we emit them. The particles from transport, energy and industry have
a number geometric mean diameter of 30~nm (Section~\ref{sec:emissions}), and
after emission their BC cores can grow only by coagulation.

We suspect that our model removes too little BC in convective updrafts. The
error grows with height, whereas surface BC over the source regions has a bias
of only $-10\%$, which suggests that the excess arises as the air is lifted.
Convection is also the largest sink of BC in our model, and other models that
reduced the same bias did so mainly with stronger removal in convective
updrafts and in ice clouds \cite{WangQ2014,Samset2014}. Our scheme
(Section~\ref{sec:removal}) removes the same fraction of the activated
particles on every path through a column. Summed over 2022, this fraction is
42\%. More than half of the activated particles in air that rises to 12~km
therefore reach the upper troposphere, although this air condenses nearly all
of its water. In addition, air that is entrained above the cloud base loses
particles only if its own ascent brings it to saturation. This last point may
be important, since when \citeA{Yu2019} added the removal of entrained aerosol
to a global model with far too much BC in the upper troposphere, the simulated
BC over the tropical Pacific fell within the variability of the aircraft
measurements. Another possible explanation is that too little BC is removed in
ice clouds, because below 258~K our model limits the removal of all particles that do not consist
mainly of BC or dust, which includes coated BC.

\subsection{Sulfate}
\label{sec:sulfate}

The sulfate burden is twice that of CAM-chem and MERRA-2 and slightly above the
AeroCom range. To find the reasons, we compare the production and the lifetime. Our
simulation emits 81.5~Tg of sulfur in 2022, and 60\% of this becomes sulfate,
slightly more than half of it in cloud water. Both the production and the lifetime are
higher than in CAM-chem. The production is 1.6 times that of CAM-chem and the lifetime is
1.4 times as long (8.1~days compared with 5.9~days), so the production explains
slightly more of the difference from that model. Compared with the AeroCom models,
however, only the lifetime is unusual. Our production equals the AeroCom median of 143~Tg
of sulfate per year \cite{Gliss2021}, whereas our lifetime is longer than in all of these
models (1.8 to 7.0~days).

\begin{figure}
\noindent\includegraphics{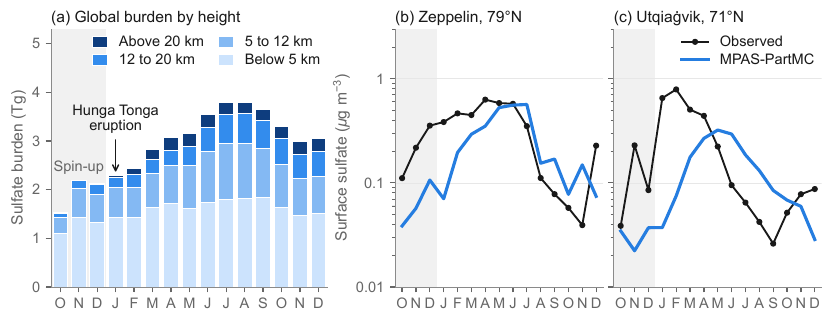}
\caption{Sulfate in the simulation. (a)~Most of the increase of the global
burden during 2022 is above 12~km. It is caused by the eruption of Hunga Tonga
and by a stratosphere that was still filling after the spin-up. (b, c)~At two
Arctic stations, the surface sulfate is too low in winter and early spring and
too high from July to October.}
\label{fig:sulfate}
\end{figure}

The lifetime is long because 48\% of the sulfate is above 5~km (Figure~\ref{fig:sulfate}a),
and sulfate that forms from $\chem{SO_2}$ above the clouds is removed slowly.
Half of the secondary organic aerosol is also above 5~km. Both species form
aloft from gases lifted by convection, and our model removes gases in
convective updrafts only according to their solubility
(Section~\ref{sec:removal}). We therefore suspect that both burdens are high
because convection removes too little of the soluble precursors.

The sulfate burden was also still increasing in 2022. Most of the increase between the two Decembers, 61\%, is above 12~km, where it has two causes. First, the
eruption of Hunga Tonga on 15~January 2022 injected $\chem{SO_2}$ into the
stratosphere, and the sulfate above 20~km rose from 0.02~Tg in December 2021 to
0.21~Tg in March 2022 and stayed high for the rest of the year. The emissions
of CAM-chem and MERRA-2 do not include this eruption, although MERRA-2 can respond
to it through the assimilated optical depth. Second, our simulation started with
a clean stratosphere. Aerosol stays there for about a year, so three months of
spin-up are not enough to fill it. For comparison, CAM-chem has about 0.2~Tg of
sulfate above 20~km throughout 2022, even without the eruption. Our model also
does not include new particle formation or carbonyl sulfide, so its
stratospheric aerosol is incomplete. However, the sulfate above 12~km is only 21\% of the burden of 2022. Without it, the
lifetime would be about 6.4~days, so it explains part of the long lifetime, but it is not
the main reason why the burden is high.

Near the surface the excess of sulfate is smaller. In the Arctic, the annual mean surface
sulfate is within a factor of two of the
measurements at two stations, but its seasonal cycle is wrong
(Figure~\ref{fig:sulfate}b,c). We compare it with measurements of non-sea-salt
sulfate at Zeppelin \cite{ebas_zeppelin_so4} and at Utqia\.gvik
\cite{pmel_barrow_chemistry}, where the measurements and the simulated values
are for particles below 1~$\mu$m. Our simulation does not reproduce the Arctic
haze of winter and early spring \cite{quinn2007arctichaze}. From January to
April 2022 it has about half of the measured sulfate at Zeppelin and a quarter
at Utqia\.gvik, while from July to October it has 1.6 and 2.5 times the
measured values. CAM-chem has the same winter deficit. Models of the CAM5
family are known to have too little aerosol in the Arctic winter, and this has
been traced to wet removal and convective transport on the way to the Arctic
\cite{wang2013remote}. Our winter deficit may also affect the origin of the Arctic BC, which we discuss in
Section~\ref{sec:bc}.

\subsection{Consequences for the Particle-Resolved Results}
\label{sec:evalsummary}

These comparisons show which results of the next section are more reliable than others. Near the surface, the errors of the simulated aerosol are mostly similar to those of
other global models, and BC agrees well with the measurements. The number of
particles larger than 50~nm is also realistic at most stations outside the polar regions. Most of the
results in Section~\ref{sec:mixing} are for this part of the atmosphere, namely for the
lowest layer or the lowest kilometer. The largest errors, in contrast, are aloft, where there is too much
sulfate, organic matter and BC, and too many CCN. They affect the results for the whole column, such as the
mean age of the BC (Section~\ref{sec:lifetime}) and the radiative effect
(Section~\ref{sec:dre}). The long lifetimes also give the
particles more time to collect secondary mass, which probably affects their mixing state at
all heights. In addition, because our model has no new particle formation, the shares of fires
and other primary sources in the CCN are probably too high.

%% file: sec_mixing.tex
\section{Sources, History and Mixing of the Particles}
\label{sec:mixing}

Each particle in the simulation has its own composition and a record of where,
when and by what kind of source it was emitted. This section shows what we can
learn about the global aerosol from this information.

\begin{figure}
\noindent\includegraphics{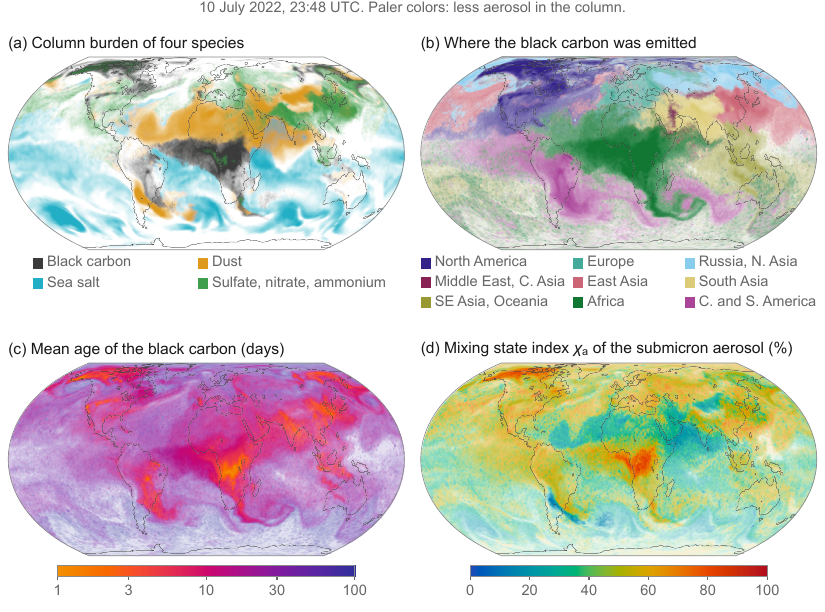}
\caption{The simulated aerosol at one moment, computed from all the particles in
each column. Plumes can be followed from their sources across the oceans while
the particles age and mix with particles from other sources. The color in (a)
shows the species whose burden is highest relative to its range on this day, and the
color in (b) is dominated by the region that contributed the most BC. The index
in (d) is 100\% if all the particles have the same composition (internal mixture) and 0\% if each
particle contains only one species (external mixture).}
\label{fig:gallery}
\end{figure}

Figure~\ref{fig:gallery} shows the aerosol at one moment, before we average
over the year or over regions in the rest of the section. The smoke from the
fires in central Africa is an example of how these properties are related. Near
the fires, the BC is on average 2~days old and the particles are similar to
each other, with a mixing state index of 75\%. This index is 100\% if all particles have the
same composition (internal mixture) and 0\% if each particle contains only one species
(external mixture). The smoke then crosses the
Atlantic with the trade winds. Off the northeastern coast of South America,
80\% of the BC in the column still comes from Africa, but its mean age is
19~days and the index has fallen to 43\%, because the air now also contains sulfate, dust and older particles from other sources, whose
composition differs from that of the smoke particles. Farther south,
storms carry smoke from Africa and South America over the Indian Ocean, where
the two plumes wind around each other.

Models without resolved particles can also follow the source and age of the
aerosol, but they need additional tracers for each category, which must be
chosen before the simulation. Here, this information is part of every particle,
so we can combine source, age, size and composition in any way after the
simulation. The following subsections use it to show how the particles are
mixed, where they come from, how long they stay in the atmosphere and how they
change on the way. Unless stated otherwise, the results are means over the 36
particle snapshots of 2022.

For a particle that has coagulated, our output contains the record of only one of
its parents (Section~\ref{sec:emissions}), and this parent is often smaller and
younger than the other. This affects 36\% of the particles below 1~km. To see how much
it matters, we used three times in December 2022 for which we also have the records of the other parents. Counting all the parents changes the shares of the
sources and regions by at most 3 percentage points for the CCN and by at most 7
for the BC mass. The ages change more. The mean age of the BC increases by 16\%
in the column and by 32\% below 1~km, so the BC ages in this section are
underestimates.

\subsection{The Mixture of Particles}
\label{sec:populations}

\begin{figure}
\noindent\includegraphics{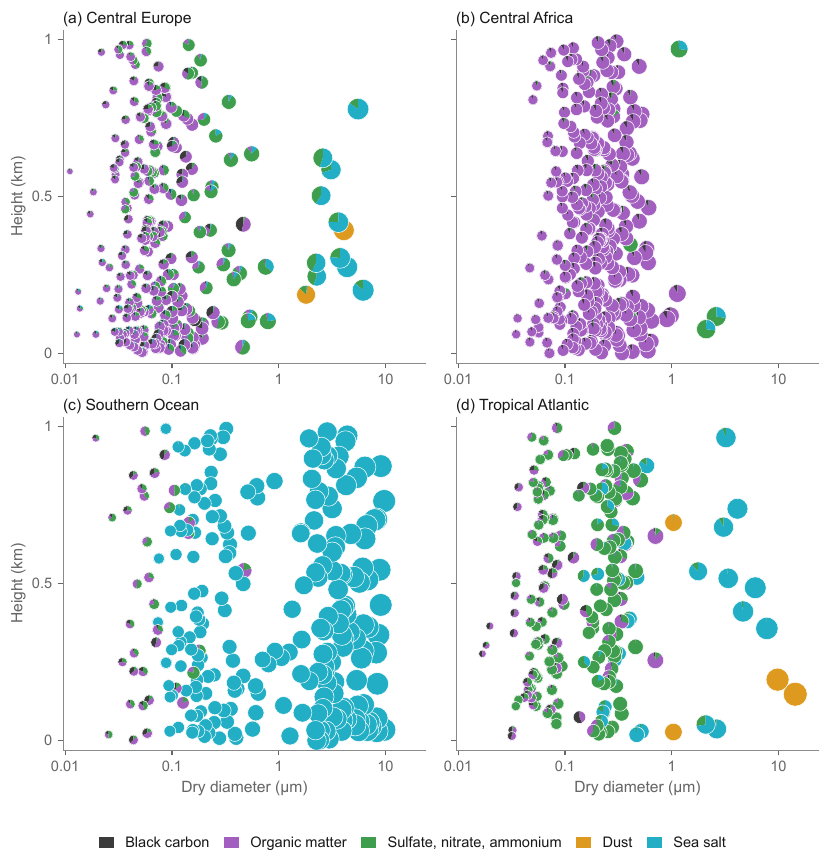}
\caption{The computational particles in the lowest kilometer of four model
columns on 10 July 2022. Each circle is one computational particle and shows its
dry composition by mass. All are drawn in the same way, although a small particle
usually represents many more real particles than a large one. Larger circles are
larger particles, but not to scale.}
\label{fig:pies}
\end{figure}

Figure~\ref{fig:pies} shows every computational particle below 1~km in four
model columns. Over central Europe, there are many small particles that consist
mostly of BC and organic matter next to larger ones that consist mostly of
sulfate, nitrate and ammonium. The coarse particles are sea salt that has taken
up nitrate and sulfate, and a few dust particles. Over central Africa, almost all
particles come from fires and look alike. Over the Southern Ocean, most
particles are sea salt, and the few others are small carbonaceous particles that
have traveled a long way. Over the tropical Atlantic, the submicron particles
have become mostly sulfate, nitrate and ammonium, while the dust above 1~$\mu$m has hardly changed.

\begin{figure}
\noindent\includegraphics{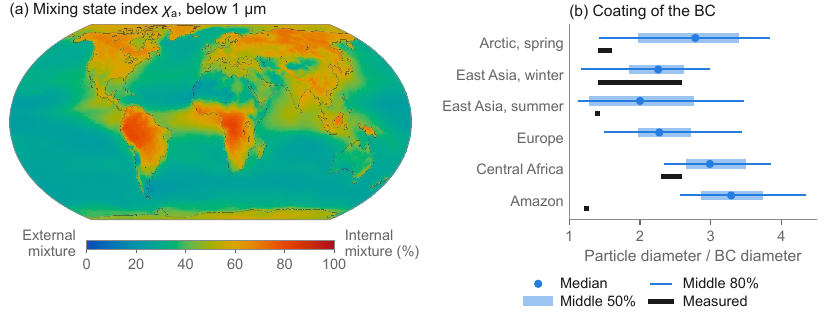}
\caption{(a) Annual mean mixing state index $\chi_\mathrm{a}$ of the submicron
aerosol in the lowest model layer in 2022. (b) Ratio of the diameter of a
particle to the diameter of its BC near the surface, for BC diameters near
200~nm. The simulated distributions are weighted by the mass of BC. The measured
values are the ranges given in the text.}
\label{fig:chi}
\end{figure}

The mixing state index $\chi_\mathrm{a}$ \cite{Riemer2013} summarizes such a
population in one number, which is 0 for an external mixture and 100\% for an
internal mixture. We distinguish BC, dust, sea salt, primary organic matter,
secondary organic aerosol and secondary inorganic aerosol (sulfate,
nitrate, ammonium and methanesulfonate).
Figure~\ref{fig:chi}a shows the index for the particles with dry diameters below
1~$\mu$m. In the lowest layer, it has an area-weighted mean of 39\%, so the
submicron aerosol near the surface is on average closer to an external than to
an internal mixture. The small number of computational particles does not change this
conclusion, because it makes the index too high rather than too low
(Section~\ref{sec:cost}).

The index is high where the particles resemble each other. This is the case over the
biomass-burning regions, where most particles come from the same kind of source, and over
the industrial regions of East Asia and Europe, where secondary species condense on primary
particles close to the sources. The index is lowest over the
deserts and over the remote oceans, where sea salt mostly remains on different
particles from the other species. Summed over all particle sizes, most of the sulfate is
also on other particles than the sea salt, except over the Southern Ocean, where sea-salt particles
contain about two thirds of it.

The index is weighted by mass, so it mostly describes the largest particles of
the size range. Particles of 0.3 to 1~$\mu$m contain two thirds of the
submicron mass. The smaller particles, however, are better mixed. In the lowest
kilometer, the mean index is 63\% for the particles below 0.1~$\mu$m and 45\%
for those of 0.3 to 1~$\mu$m, but the regional pattern is broadly similar.
Above 1~$\mu$m the pattern is different. The index is high over most of the
ocean, where almost all coarse particles are sea salt, and low where dust and
sea salt meet but remain on separate particles, for example west of the Sahara
and over the Arabian Sea.

\citeA{Zheng2021} estimated the same index for submicron particles by training a
machine-learning model on particle-resolved box simulations and applying it to
the output of a global modal model. They find a mean of 67\%, with the highest
values over the remote oceans, where our values are lowest. This is a large disagreement, and our small number of particles does not explain it, because
it makes our index too high.
Their training simulations represent the boundary layer without cloud processing,
and sulfate is their only inorganic secondary species, while our model has no new particle formation. Any of these differences could change the
index, so we cannot say which estimate is closer to the atmosphere. The agreement is much
better when only two groups of species are
distinguished. For the mixing of BC with all other species, our mean is 70\%,
compared with 68\% \cite{Zheng2021} and 73\% \cite{Zheng2021acp}. For the mixing
of hygroscopic with other species, it is 53\%, compared with 56 and 58\%. The studies therefore agree on how BC is mixed with
the other species, and the disagreement is mainly about how the other species are mixed with
each other.

We can also calculate the distribution of the coating of BC from the particles
(Figure~\ref{fig:chi}b). We describe it by the ratio of the diameter of a
particle to the diameter of its BC. Single-particle soot photometers measure
this ratio for BC diameters near 200~nm, so we use simulated particles with BC
diameters between 130 and 280~nm. The ratio varies strongly within each region.
For example, over East Asia in summer a quarter of the BC has a ratio below 1.3
and another quarter a ratio above 2.8. Over central Africa and the Amazon,
almost all of the BC has a ratio above 2, because fires emit much more organic
matter than BC.

These coatings are mostly thicker than measured. The error is largest over the
Amazon, where the simulated median ratio is 3.3, whereas the coatings of 23 to
27~nm that \citeA{Holanda2023} measured at the tower site ATTO correspond to a ratio of only
1.2 to 1.3. In the Arctic spring, the simulated median is 2.8, compared with
measured ratios of 1.4 to 1.6 \cite{Zanatta2018,Kodros2018,Ohata2021}. Over
East Asia, the median of 2.3 in winter is within the range measured in Beijing
(1.4 to 2.6), but the median of 2.0 in summer is higher than the 1.4 measured
there \cite{Liu2019Beijing}. Over central Africa the median is only slightly
too high, with 3.0 compared with 2.3 to 2.6 in aged smoke from African fires
\cite{Taylor2020}.

Global models have long been found
to coat BC too thickly. One cause is that a mode or a size bin does not have any
particles without BC, so all of the condensing mass is shared with the BC
\cite{Kodros2018,Shen2024}. MPAS-PartMC does have particles without BC, but its
coatings are still too thick. We see two likely causes. First, every emitted
carbonaceous particle contains the BC and all of the primary organic matter of
its source (Section~\ref{sec:emissions}), so a particle from a fire already has
a thick coating when it is emitted. Second, the BC stays in the atmosphere too
long (Section~\ref{sec:budgets}) and has more time to collect secondary mass.

\subsection{Where the Particles Come From}
\label{sec:bc}

From the record of each particle we know which sources and regions the aerosol at any place
comes from. We first use it for the CCN, whose origin cannot be measured directly, and then for
BC, for which we can compare the result with other studies.

\begin{figure}
\noindent\includegraphics{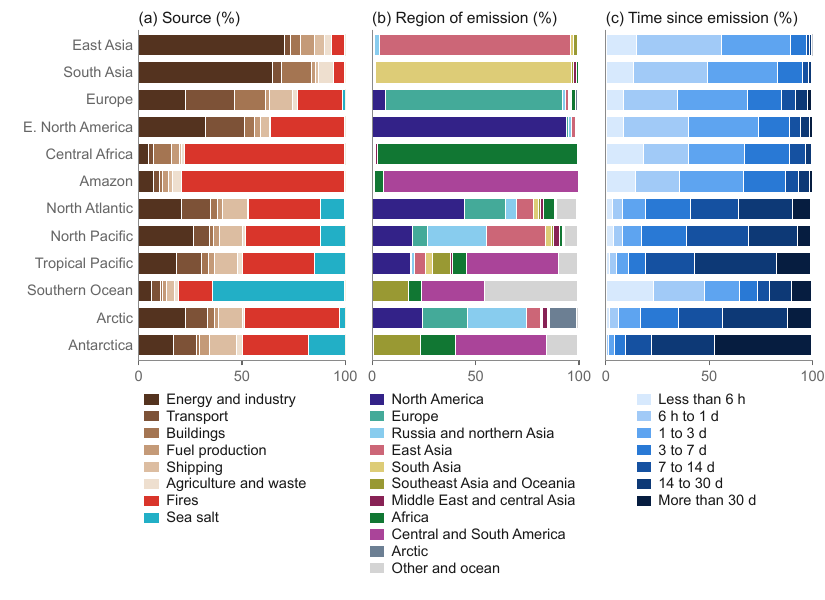}
\caption{Source, region of emission and age of the particles that activate at a
supersaturation of 0.3\%, below 1~km in 2022. Over the continents most CCN are
from the region itself and a few days old. Over the oceans they come from several
continents and are often older than a week.}
\label{fig:ccnorigin}
\end{figure}

Figure~\ref{fig:ccnorigin} divides the CCN below 1~km at a supersaturation of
0.3\% by source, by region of emission and by age. We use the source of the
original particle, so a particle from a fire still counts as a fire particle if
it activates because it has taken up sulfate. In the global mean, 38\% of the
CCN come from fires, 29\% from energy production and industry, and only 4\% are
sea salt. MPAS-PartMC does not include new particle formation, so every CCN starts
as an emitted particle, and these shares are upper limits. The missing source may
be large, since \citeA{Merikanto2009} estimated with a global model that 45\% of the
CCN in low clouds at a supersaturation of 0.2\% come from nucleation.

Over the polluted and the burning continental regions, 86 to 97\% of the CCN
were emitted in the region itself, and most of them are less than 3~days old.
In contrast, the CCN over the oceans and the polar regions come from several continents. For
example, over the tropical Pacific 45\% of the CCN come from Central and South
America, and more than half are older than 14~days. In the Arctic, Russia and
northern Asia, North America and Europe each contribute between 22 and 29\%,
and almost half of the CCN come from fires. Antarctica has the oldest CCN, with
47\% older than 30~days.

Sea salt is 12\% of the CCN over the North Atlantic and the North Pacific and
64\% over the Southern Ocean. For the northern oceans, this agrees with
measurements in the marine boundary layer, where sea spray is mostly less than
30\% of the CCN \cite{Quinn2017}. For the Southern Ocean, however, our share is
probably too high. \citeA{Quinn2017} found shares up to 65\% there, but at a
supersaturation of 0.1\%, at which the contribution of sea salt is largest,
whereas ours is for 0.3\%. In marine air in summer, \citeA{Fossum2018} found 8
to 51\% at supersaturations of 0.2 to 0.3\% and wind speeds up to
$16\unit{m\,s^{-1}}$, and 60 to 100\% in two events with much sea salt. We
would also expect our share to be too high, because our model has no new particle
formation.

\begin{figure}
\noindent\includegraphics{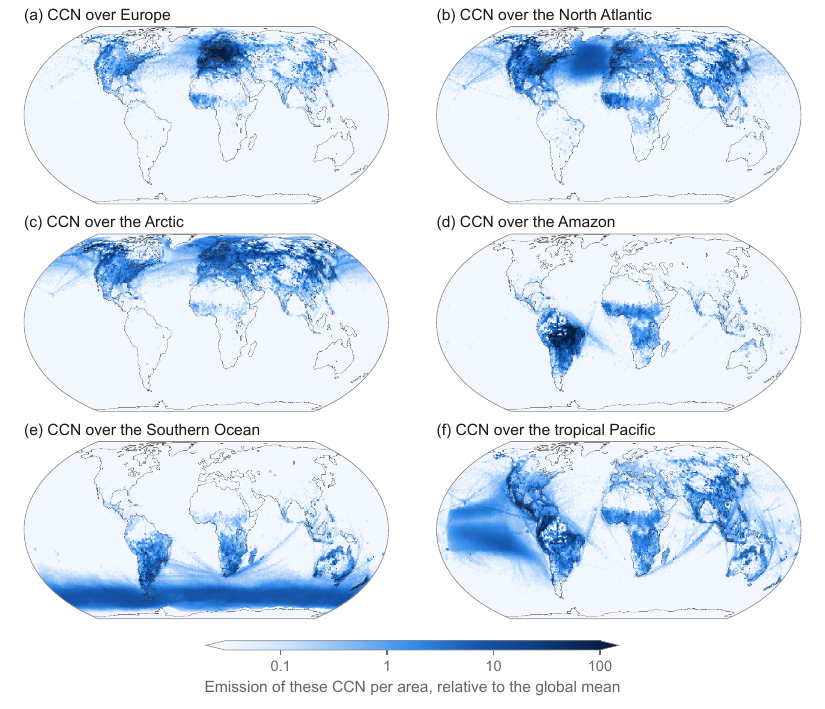}
\caption{Where the CCN over six regions were emitted. The maps show the emission
of the particles that activate at a supersaturation of 0.3\% and are below 1~km
over the region, in 2022.}
\label{fig:footprints}
\end{figure}

Because each particle records the column in which it was emitted, we can also map
where the CCN of a region were emitted (Figure~\ref{fig:footprints}). About half
of all CCN below 1~km are within 1,000~km of their origin, and 30\% are more than
2,000~km away. The CCN over the Amazon come mostly from South America, but the
savannas on both sides of the equator in Africa also contribute. The shipping
lanes of the South Atlantic and the Indian Ocean are visible in the maps for the
Southern Ocean and the tropical Pacific.

For BC, we can compare the origin with other studies. At ATTO in the central Amazon, \citeA{Holanda2023} attributed about 60\% of the BC in the
wet season and 30\% in the dry season to smoke from Africa. In our simulation,
Africa contributes 28\% of the BC in the lowest layer from February to May and
12\% from August to November. The seasonal contrast is right, but our shares are
less than half of those measured. The two global models that \citeA{Holanda2023}
compared with their measurements also have too little BC from Africa, by about half. Counting only one parent explains a small part
of this, since in December the African share over the Amazon increases from 38 to 45\% when all parents are counted. Most of the difference therefore remains, and
our simulation probably brings too little smoke across the Atlantic.

In the Arctic, Russia and Europe together contribute 66\% of the BC in the lowest
layer in January, and North America contributes 7\%. In July, North America
contributes 52\%, mostly from boreal fires, and sources within the Arctic
contribute 30\%. Models with tagged tracers and Lagrangian models agree that
Russia and Europe dominate at the surface in winter and fires in North America in
summer \cite{Stohl2006,Zhu2020,Ikeda2017}. Our annual shares of East and South
Asia, however, are clearly lower than in other studies. They are 4\% in the
lowest layer and 20\% in the column, compared with about 8 to 20\% and 25 to 40\%
\cite{Xu2017,Ikeda2017,Matsui2022}. This may be related to the missing Arctic
haze (Section~\ref{sec:sulfate}). If our simulation brings too little aerosol to
the Arctic in winter and early spring, the annual mean gives too little weight to
the time of the year when the Asian share of the column is largest \cite{Xu2017}.

\begin{figure}
\noindent\includegraphics{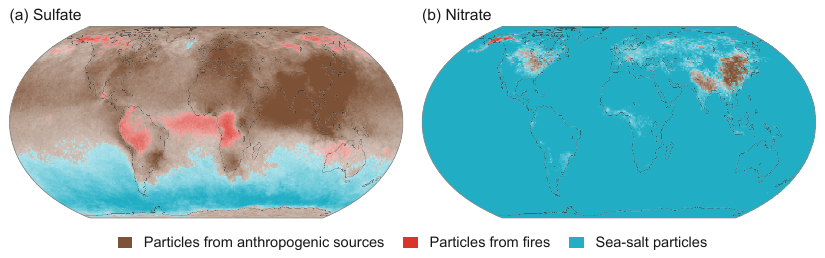}
\caption{The type of particle that contains the largest share of (a)~the sulfate
and (b)~the nitrate below 1~km in 2022. The color is paler where this share is
smaller.}
\label{fig:carriers}
\end{figure}

In contrast to BC, sulfate and nitrate form in the atmosphere, so they have no emission
record of their own. However, we can determine how they are distributed over the
different types of particles (Figure~\ref{fig:carriers}). Below 1~km, 64\% of
the sulfate is on particles from anthropogenic sources, 20\% on particles from
fires and 12\% on sea salt. South of about 30$^\circ$S, sea salt contains the
largest share. The nitrate is distributed very differently, since sea salt
contains 87\% of it, and carbonaceous particles contain more only in polluted
regions, mainly in eastern China and northern India. This is consistent with
the high share of coarse nitrate in the column, which is probably too high
(Section~\ref{sec:budgets}).

\subsection{How Long the Particles Stay in the Atmosphere}
\label{sec:lifetime}

The mean age of the BC mass is 4.3~days in the lowest layer and 15.4~days in the
whole column. If all BC had the same chance of being removed in a day, whatever its age, the column age
would be equal to the BC lifetime of 8.9~days (Section~\ref{sec:budgets}). The column age is
much longer, so older BC is removed more slowly. The BC that escapes removal in the
first days is found above the clouds and far from the sources, where removal is
slow.

The slower removal of older BC can be seen in Figure~\ref{fig:aging}a,b, which
shows how much of the BC is left with time since emission. We computed these
curves from the three times in December for which we have the records of all
parents, and only for sources that do not change much from day to day, because we compare BC that was
emitted on different days. After
one week, between 27 and 38\% of the BC is left, depending on the source,
compared with the amount of the first day. Later the loss slows down, and about
6\% of the BC from transport and shipping is still in the air after a month.
The BC from buildings is removed fastest. Coarse sea salt is removed much
faster than BC, but 2\% of it is left after two weeks. These old particles are
rare in the global mean, but not in remote regions such as Antarctica, where
47\% of the CCN are older than 30~days. Because our model has too much BC in
the upper troposphere (Section~\ref{sec:bcprofile}), it probably also removes the older BC
too slowly.

\subsection{How the Particles Change With Age}
\label{sec:aging}

\begin{figure}
\noindent\includegraphics{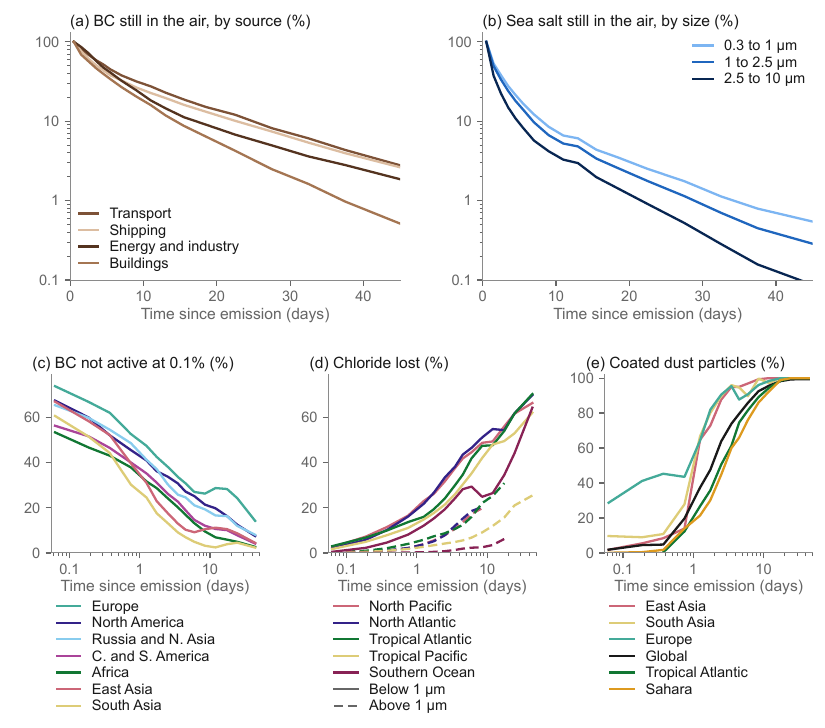}
\caption{How the particles are removed and how they change with the time since
their emission. (a,~b)~The BC from four sources and the sea salt in the whole
column, relative to the amount that is less than one day old. (c)~The share of the BC
that is in particles that do not activate at a supersaturation of 0.1\%, by region
of emission. (d)~The chloride lost from sea-salt particles, relative to the
emitted chloride. (e)~The share of the dust particles with more than 1\% of
soluble mass. Panels (c--e) are for particles below 1~km, and (d) and (e) are for
particles that have not coagulated.}
\label{fig:aging}
\end{figure}

Figure~\ref{fig:aging}c--e shows how three properties change with the age of the
particles below 1~km. The curves describe only the particles that are still in
the air, so they are also affected by removal and transport.

Fresh BC is often in particles that do not act as CCN. Between 53 and 74\% of the
youngest BC is in particles that do not activate at a supersaturation of 0.1\%.
This share falls to half of its initial value after about 1~day for BC from South
and East Asia, where a lot of sulfate and nitrate condenses, and after 2 to 3~days
for BC from the other regions. Clouds preferentially remove the particles that do activate, which
keeps this share higher, so the BC probably becomes active somewhat faster than these
times suggest. A single aging time, as used in many global
models, cannot represent this range \cite{Fierce2015}. The aging appears to be
slow compared with measurements in polluted air. In the plume of Nagoya, for
example, the share of BC particles with a thick coating increased from 35 to 63\%
within 12~hours \cite{Moteki2007}, although a coated particle is not necessarily active at 0.1\%. The slow aging does not
contradict the thick coatings of Section~\ref{sec:populations}. Primary organic matter makes
a coating thick from the time of emission, but it takes up little water, so many of these particles
still need sulfate or nitrate to become CCN.

Sea salt loses chloride when it takes up sulfuric and nitric acid. In our
simulation, particles below 1~$\mu$m have lost 28 to 44\% of their chloride
after 4 to 5~days and larger ones 2 to 15\%, with the smallest losses over the
Southern Ocean. This is clearly less than measured. For example, over the
northern South China Sea in winter \citeA{Hsu2007} found that 86\% of the
chloride was missing from the particles below 2.5~$\mu$m and 29\% from the
larger ones. In our simulation, the loss in this region from November to
January is only 10\% below and 8\% above 1~$\mu$m. At Neumayer in Antarctica,
\citeA{Teinila2014} found 51\% below and 22\% above 1~$\mu$m, compared with 14
and 2\% in our simulation. Our model therefore replaces too little chloride, even far from pollution. This is
unexpected, because nitric acid replaces chloride and our simulation probably has too much
nitrate on coarse particles (Section~\ref{sec:budgets}).

Most dust particles acquire a coating within days, but most of the dust mass does
not. After 2 to 3~days, 64\% of the dust particles have more than 1\% of their dry
mass in sulfate, nitrate, ammonium and chloride. These are mostly small particles,
and they contain only 8\% of the dust mass. Dust in the polluted air of South and
East Asia is coated much faster than dust over the Sahara, where the share is 45\% at the same age. A single average composition for all the dust would
hide this difference between the small and the large particles.

\subsection{Sensitivity of CCN and Radiation to the Mixing State}
\label{sec:dre}

We can also use the particles to test how much a diagnostic depends on the mixing state. To do this, we replace the composition of the particles by
averages but keep the size and number of the particles. This changes only the
calculation of the diagnostic. In a model with modes or size sections, in
contrast, the averaging happens at every time step and also affects how the
particles age, grow and are removed. The size distribution is then different as
well. The changes given here are therefore not estimates of the error of such a model. They only
show how strongly each diagnostic responds to the composition of the particles at a given
moment. We average within three size ranges, which correspond roughly to the Aitken,
accumulation and coarse particles, and for the radiation also over the whole grid cell as an
extreme case.

If the particles below 0.1~$\mu$m, between 0.1 and 1~$\mu$m, and above 1~$\mu$m
are averaged separately, the global mean CCN concentration below
1~km increases by 4\% at supersaturations of 0.1 and 0.3\%. The increase comes
from fresh particles of BC and organic matter, which do not activate with their
own composition but do activate with the average one.

For the radiation, we computed the clear-sky shortwave direct radiative effect
offline from the particle snapshots, because the aerosol does not affect the
radiation in our simulation. We used the same radiation scheme as in the
simulation \cite{Iacono2008}. We treat each computational particle as a sphere
with a BC core and a shell that is a volume mixture of the other species and the
aerosol water. The refractive indices are those of \citeA{BondBergstrom2006} for
BC, \citeA{Toon1976} for the inorganic salts, \citeA{HaleQuerry1973} for water,
\citeA{Hess1998} for sea salt and organic matter, and \citeA{Albani2014} for
dust. We assume that organic matter does not absorb. We then repeat the
calculation with the average composition and water content of the particles in
each of the same three size ranges, and with those of the whole grid cell.

The radiative effect at the top of the atmosphere is $-7.9~\mathrm{W\,m^{-2}}$
(Table~\ref{tab:dre}). For comparison, \citeA{Yu2006} give $-5.5~\mathrm{W\,m^{-2}}$ over the
ocean, based on measurements, and $-4.9~\mathrm{W\,m^{-2}}$ over land, based on
satellite retrievals and models. Our value is too strong, because the simulated
optical depth is too high (Section~\ref{sec:aod}). When the three size
ranges are averaged separately, the extinction increases by 1.5\% and the
absorption by 3\%, and the radiative effect changes by less than 1\%. When the
whole grid cell is averaged, the effect becomes 9\% stronger, mostly because of
the extinction of the coarse particles.

\begin{table}
\caption{Optical depth (AOD), absorption optical depth (AAOD) and
single-scattering albedo (SSA) at 550~nm, and clear-sky shortwave direct
radiative effect (DRE), for the resolved particles and for two averages of their
composition. Values are global means for 2022.}
\label{tab:dre}
\centering\small
\begin{tabular}{lccccc}
\hline
 & & & & \multicolumn{2}{c}{DRE ($\mathrm{W\,m^{-2}}$)} \\
Particles & AOD & AAOD & SSA & Top of atmosphere & Surface \\
\hline
Resolved & 0.255 & 0.0070 & 0.973 & $-7.88$ & $-10.79$ \\
Averaged in three size ranges & 0.259 & 0.0072 & 0.972 & $-7.93$ & $-10.94$ \\
Averaged in the whole grid cell & 0.281 & 0.0063 & 0.978 & $-8.58$ & $-11.32$ \\
\hline
\end{tabular}
\end{table}

With only 20 computational particles per grid cell, these changes are uncertain.
To see how much this matters for the optical properties, we drew random subsets of
20 particles from short simulations with 1,000 particles per grid cell. When the
three size ranges are averaged separately, the subsets give 80--86\% of the
change of the absorption and 41--50\% of the change of the extinction. Both changes are therefore probably too small in Table~\ref{tab:dre}.

These tests include only the immediate effect of the composition on a diagnostic. The mixing
state also has an effect over the whole lifetime of the particles, because it determines when they become
CCN and can be removed by clouds (Section~\ref{sec:aging}). This effect may be much larger,
and it can only be measured by averaging the composition at every time step of a simulation.

%% file: sec_cost.tex
\section{Particle Number and Cost}
\label{sec:cost}

\subsection{Effects of the Number of Computational Particles}
\label{sec:sampling}

The target of 20 computational particles per grid cell is a compromise between accuracy
and cost. For this first global simulation we chose to cover a full year, so that the
results include all seasons and regions. With 1,000 particles per grid cell, the same year
would cost about 50 times as much (Section~\ref{sec:runcost}). How many particles are needed
depends on the quantity of interest and on the region and time over which it is averaged.

A limited number of particles causes both random errors and biases. The random errors
become small when we average over many grid cells and times, but the biases can remain.
Biases can arise in two ways: when we calculate a property from the particles, and when
the model simulates how the particles evolve.

For a given population, the mass and CCN concentrations are weighted sums over the
particles, so sampling does not bias them. The shares of sources and regions and the mean
ages in Section~\ref{sec:mixing} are ratios of such sums over many grid cells, so their
bias is small. Quantities that are nonlinear in the population, in contrast, are biased.
For example, a small sample looks more internally mixed than the population from which it is
drawn, so its mixing state index is too high on average \cite{Gasparik2020}. Earlier work
with PartMC indicates that hundreds to thousands of particles per grid cell are needed to
resolve the mixing state \cite{Gasparik2020,Curtis2017,Curtis2024}, so our simulation is
under-resolved in this respect. The effects of averaging the composition are also biased
(Section~\ref{sec:dre}).

The number of particles also affects how the aerosol evolves, because processes such as
condensation and coagulation are nonlinear in the population. For example, nitric acid
condenses on coarse sea salt and dust, and with only 20 particles the amount of these
coarse particles varies at random from one grid cell to the next. Grid cells with too many
of them run out of nitric acid, so their additional uptake does not make up for the missing
uptake in grid cells with too few, and the burden of nitrate becomes too low. In a one-day
test, the global burden of nitrate was 2\% lower with 20 particles than with 1,000, and
the burdens of the other species agreed within 1\%. These differences are small, but they
could grow in a longer simulation, because most species stay in the atmosphere for longer
than a day.

We therefore consider 20 particles per grid cell reasonable for a first estimate of
burdens, CCN concentrations, source contributions and mean ages over large regions and long
times. The mixing state indices and the effects of averaging are more uncertain, and for
the index we know only the direction of the bias. To find how many particles each quantity
needs, the same period should be simulated with different numbers of particles, for long
enough that most of the aerosol is replaced.

\subsection{Cost}
\label{sec:runcost}

The simulation ran on 512 CPU cores, with one parallel task per core. The cores
were on four nodes, each with two 64-core AMD EPYC 7763 processors. The 457
simulated days cost 91,000 core-hours including the output, of which 76,000 were
for the year 2022. This year took about 6~days to compute. The cost per
simulated day rose from 170 core-hours in January to 240 in December, although
the number of computational particles stayed at 51 million, because the chemistry became
more expensive. For comparison, a
simulated day of MPAS-Atmosphere alone costs about 9 core-hours at this
resolution, so the particles, the gases and their chemistry increase the cost by a
factor of more than 20. The cost is roughly proportional to the number of
computational particles, so the same simulation of 2022 with 1,000 particles per
grid cell would cost about 4~million core-hours.

%% file: sec_conclusions.tex
\section{Conclusions}
\label{sec:conclusions}

In this paper we presented MPAS-PartMC version 1.0, a global aerosol model in
which every computational particle has its own composition, source and age. We used it to run
the first global particle-resolved aerosol simulation, which covers the year 2022 at 120~km
with a target of 20 computational particles per grid cell. The simulation shows that this
approach is feasible, since the full year cost 76,000 core-hours and took about 6~days on 512
CPU cores. Three parts of the method
made this possible. The first is the flux-matched
velocity, with which the particles move as points through the MPAS mesh while
their number per unit air mass stays as uniform as that of an Eulerian tracer,
apart from an excess in the lowest layer that vertical mixing removes. The second
is the use of particle weights that are powers of two. They keep the number of
computational particles per grid cell between fixed bounds and make the doubling
step exact. The third is the use of column transition matrices, which apply
boundary-layer mixing and convection to particles and gases in the same way.

In many respects, the simulated aerosol is comparable to that of established models. The
burdens and lifetimes of BC, dust and sea salt are within the range of the global models that
took part in the AeroCom comparison. Surface BC has a bias of only $-10\%$ compared with
filter measurements in the United States and Europe, and the coarse-mode optical depth has the
same bias compared with the AERONET sun photometers. The surface concentrations of sulfate,
nitrate and organic carbon have larger errors, similar to those of other global models, and
ammonium is clearly too high. The number of particles larger than 100~nm is within a factor of
two of the measurements at 15 of 18 surface stations and in all ten ocean regions below 2~km.
There are too few smaller particles, especially over the oceans, which is consistent with the
absence of new particle formation in our model.

The largest deficiency is that there is too much aerosol aloft. The burdens of sulfate and of
organic aerosol are about twice those in the MERRA-2 reanalysis, so the fine-mode optical depth
is twice that measured by AERONET. Over the remote oceans, BC between 8 and 12~km is about five
times higher than the aircraft measurements. Between 4 and 12~km, there are also about twice as
many particles larger than 100~nm as measured, and too many CCN at low supersaturations. We
suspect that our model removes too little aerosol and soluble gas in convective updrafts. Near
the surface, the seasonal cycle of nitrate is too weak, and the Arctic haze of winter and
spring is missing. Some of these deficiencies are shared with other global models, such as too
much BC aloft and too little aerosol in the Arctic winter. Others are larger in our simulation,
particularly the high burdens of sulfate and organic aerosol.

Because each particle has its own composition and a record of its emission, a single
simulation shows how the particles are mixed, where they come from and how they change with
age. In our simulation, the submicron aerosol near the surface is on average closer to an
external than to an internal mixture, and it is more internally mixed over biomass-burning
regions than over the remote oceans. Even particles of similar size often differ in
composition, which most models with modes or size sections cannot represent. The origin and age
of the CCN also differ between regions. Over the continents most CCN come from the region itself
and are a few days old, whereas over the oceans and the polar regions they come from
several continents and are often older than a week. About 30\% of all CCN below 1~km are
more than 2,000~km from their origin, and fires are the largest source. The time that BC needs
to become active as CCN depends on where it is emitted. Near the surface,
between 53 and 74\% of the youngest BC is in particles that are not active at 0.1\%
supersaturation. Among the BC that is still in the air, this share falls to half of its initial
value after about 1~day for emissions from South and East Asia, but only after almost 3~days
for emissions from Europe.

The composition of the particles also reveals errors that cannot be seen by comparing only the
mass. For example, the BC mass near the surface agrees well with measurements, but the BC
coatings are mostly too thick. This is probably because we emit BC in the same particles as the
primary organic matter of its source, and because BC stays in the atmosphere too long.
Similarly, sea salt loses too little chloride.

The particle-resolved results are a first estimate, for two reasons. The first is that errors in the
simulated processes also affect the properties of the particles. The lifetimes of BC, sulfate
and organic aerosol are probably too long, so the particles are probably too old and have
collected too much secondary mass. The contribution of fires and other primary sources to the
CCN is probably too high, because our model has no new particle formation. The second reason is
that 20 computational particles per grid cell are too few to resolve the aerosol population fully. This affects the mixing state most, and we expect it
to have less effect on the burdens and other averages over large regions. We therefore have more
confidence in the large differences between regions, such as between the CCN over the
continents and over the oceans, than in the exact ages, source shares and mixing state indices.
An important next step is to find how many particles are needed for each quantity, by simulating the
same period with different numbers of particles. We also plan to add new particle formation,
to find the causes of the high sulfate and organic burdens, and to test the convective
removal.

A particle-resolved model removes one important assumption of global aerosol models, because it does
not prescribe which particles have the same composition. It can therefore also show how much
this assumption matters. If the composition of the particles in
each mode or size section is averaged at every time step, the difference from the
particle-resolved simulation shows the effect of the assumption over the whole lifetime of the
particles, including their growth, activation and removal. The assumptions about emissions,
chemistry, transport and removal remain, but they can now also be tested against measurements
of individual particles. In this way, MPAS-PartMC can help to show how all of these
assumptions affect the global aerosol and its effects on clouds and radiation.

%% file: sec_back.tex
\section*{Open Research Section}
MPAS-PartMC version~1.0 is a modification of MPAS-Atmosphere version~8.4.2
\cite{Skamarock2012}. The exact source code
that made the simulation of this paper, including PartMC and MOSAIC, is archived at
Zenodo \cite{mpaspartmc_code}. The same archive holds the scripts that prepare the
emissions, run the simulation and the tests, reduce the output and draw the figures, and
the reduced data behind every figure and table, except for the EANET measurements, which
may not be redistributed. The monthly mean fields, the monthly deposition fluxes, one
snapshot of the complete particle population for each month of 2022, and the main input
files of the simulation are in a second archive at Zenodo \cite{mpaspartmc_data}.

The input data are available from their providers. These are the EDGAR
version~8.1 emissions \cite{EDGAR81}, the QFED fire emissions
\cite{Darmenov2015}, the offline soil NO emissions \cite{hudman2012soilnox}, the catalogue of $\chem{SO_2}$ point sources
\cite{msaqso2l4v2}, the volcanic eruption database \cite{msvolso2l4v4}, the
dimethyl sulfide climatology \cite{Hulswar2022}, the CAMS reanalysis
\cite{Inness2019}, and the GFS analyses of the National Centers for
Environmental Prediction \cite{ncep_gfs_analysis}. The evaluation used
MERRA-2 \cite{Gelaro2017,Randles2017}, the CAM-chem simulation of
\citeA{tilmes2022camchembc}, the aerosol composition measured at the surface by IMPROVE \cite{epa_aqs},
CASTNET \cite{epa_castnet}, EMEP (from EBAS, \url{https://ebas.nilu.no}) and EANET \cite{eanet_data}, the
AOD from AERONET \cite<\url{https://aeronet.gsfc.nasa.gov},>{giles2019aeronet}, sulfate measured at Zeppelin from
EBAS \cite{ebas_zeppelin_so4}, particle number size distributions and CCN
from EBAS \cite{ebas_55xvk3vb,ebas_7vbxxgsq,ebas_8v8h2dm2,ebas_a6cfmady,
ebas_bmr699vw,ebas_egrd4jqu,ebas_gm89trhg,ebas_hykrccx7,
ebas_jeswp495,ebas_k7wp6zgc,ebas_ksgj4m7s,ebas_meskkszw,
ebas_ts2xupfw,ebas_u5j55tam,ebas_v28h5ctc,ebas_vvrj5r6z,
ebas_w24ufgpt,ebas_w2k6aang,ebas_wqs8qehk,ebas_z8rbrdc9,
ebas_zujs67ja} and from the ATom flights \cite{atom_aerosol_v2}, BC from the ATom flights
\cite{atom_merge_v2}, and sulfate measured at
Utqia\.gvik by the NOAA Pacific Marine Environmental Laboratory
\cite{pmel_barrow_chemistry}.

\section*{AI Tools Disclosure}
The authors used Anthropic's Claude model to assist with writing the model code
and the scripts for the simulation, tests, analysis, and figure generation.
Claude was also used to help run the simulation and processing scripts, and it
was used to copy-edit the manuscript.

\section*{Conflict of Interest}
The authors declare no conflicts of interest relevant to this study.

\acknowledgments
This work was supported by the U.S. Department of Energy, Office of Science, Office of
Biological and Environmental Research, through Phase~I of the Genesis Mission, under Award
Number DE-SCL0000259. This research used resources of the National
Energy Research Scientific Computing Center (NERSC), a Department of Energy
User Facility (project gen0019-2026). We thank the
data providers listed in the Open Research Section. We also thank the principal investigators of
the AERONET sites and their staff for establishing and maintaining the sites used in this study.